\documentclass[a4paper, 12pt]{article}
\usepackage{geometry}
\usepackage[skip=12pt, indent=18pt]{parskip}
\usepackage{times}
\usepackage[font={small, it}]{caption}
\usepackage{amsthm,amsmath,latexsym,amssymb,amsfonts,amscd}
\usepackage{mathtools}
\usepackage{mathrsfs}
\usepackage{graphics,lscape,fancyhdr,array,stmaryrd,euscript,wrapfig}
\usepackage{empheq,wrapfig}
\usepackage{verbatim,slashed}
\numberwithin{equation}{section}
\usepackage{hyperref,setspace}
\usepackage{tikz-cd}
\usepackage[numbers,sort&compress]{natbib}
\usepackage[nottoc]{tocbibind}
\hypersetup{colorlinks, linkcolor={blue}, citecolor={blue}, urlcolor={blue}}

\definecolor{dark-red}{rgb}{0.4,0.15,0.15}
\definecolor{dark-blue}{rgb}{0.15,0.15,0.4}
\definecolor{medium-blue}{rgb}{0,0,0.5}
\definecolor{blue}{rgb}{0,0,1}

\newcommand{\besubeqs}{\begin{subequations}}
\newcommand{\esubeqs}{\end{subequations}}

\newcommand{\bbl}{[\hspace{-0.69mm}[}
\newcommand{\bbr}{]\hspace{-0.69mm}]}

\newcommand{\ra}[1]{|#1\rangle}
\newcommand{\la}[1]{\langle #1 |}
\newcommand{\rs}[1]{|#1]}
\newcommand{\ls}[1]{[#1|}
\newcommand{\lra}[1]{\langle #1\rangle}
\newcommand{\lrs}[1]{[#1]}

\usetikzlibrary{arrows.meta, decorations.markings, decorations.pathmorphing}

\tikzset{
  midarrow/.style={
    postaction={
      decorate,
      decoration={
        markings,
        mark=at position .55 with {\arrow{Stealth}}
      }
    }
  }
}

\tikzset{
  midarrowwave/.style={
    decorate,
    decoration={
      snake,
      amplitude=0.7mm,
      segment length=7.9mm
    },
    postaction={
      decorate,
      decoration={
        markings,
        mark=at position 0.55 with {\arrow{Stealth}}
      }
    }
  }
}

\begin{document}


\pagenumbering{gobble}
\hfill
\vskip 0.01\textheight


\begin{center}

\begin{spacing}{1.7}
{\Large\textbf{ 
(Non)-minimal gauge and gravitational cubic interactions of \\ massive higher-spin fields}}
\end{spacing}

\vspace{0.4cm}

\vskip 0.03\textheight
\renewcommand{\thefootnote}{\fnsymbol{footnote}}
William \textsc{Delplanque}\footnote{FRIA PhD fellow of the F. R. S. - FNRS, Belgium. \hfill e-mail: william.delplanque@umons.ac.be}
\renewcommand{\thefootnote}{\arabic{footnote}}
\setcounter{footnote}{0}
\vskip 0.03\textheight

{\em Service de Physique de l'Univers, Champs et Gravitation, \\ Universit\'e de Mons, 20 place du Parc, 7000 Mons, 
Belgium}

\end{center}


\vskip 0.05\textheight

\begin{abstract}
We consider gauge and gravitational interactions of massive arbitrary-spin fields within the chiral approach at the cubic order. All nontrivial, both minimal and non-minimal, cubic interactions are constructed, including the cases of unequal masses and spins. We derive constraints on the non-minimal interactions that lead to parity-invariant amplitudes. 
\end{abstract}

\newpage
{
\hypersetup{linkcolor=black}
\tableofcontents
}
\newpage
\pagenumbering{arabic}
\setcounter{page}{1}


\section*{Introduction}
\addcontentsline{toc}{section}{Introduction}

The observation of gravitational waves from binary black-hole mergers \cite{LIGOScientific:2016aoc} has provided a new arena for scattering-amplitude methods and effective field theories (EFTs) of gravitating compact objects; see, for example, \cite{Goldberger:2004jt,Bern:2019nnu,Bern:2021dqo,Buonanno:2022pgc}. In this framework, the long-distance dynamics of spinning compact objects can be encoded in amplitudes involving massive spinning particles coupled to gravitons. The corresponding three-point amplitudes are particularly simple and provide the building blocks for higher-point processes and the post-Minkowskian expansion \cite{Vaidya:2014kza,Guevara:2017csg,Guevara:2018wpp,Chung:2018kqs,Bautista:2019tdr,Guevara:2019fsj,Arkani-Hamed:2019ymq,Bern:2020buy,FebresCordero:2022jts,Cangemi:2022bew}. A closely related problem concerns the interactions of massive higher-spin particles with photons and Yang--Mills fields. Massive higher-spin EFTs are also of interest independently of compact objects, since particles of high spin occur, for example, as composite states \cite{PDG_2024}.

Constructing interactions of massive higher-spin fields is highly nontrivial, particularly at the Lagrangian level. In the conventional symmetric-tensor description, the fields contain unphysical longitudinal components that must be eliminated by constraints. For free fields, this can be achieved with auxiliary fields, as in the Fierz--Pauli and Singh--Hagen constructions \cite{Fierz:1939ix,Singh:1974qz,Singh:1974rc}, but maintaining the correct number of degrees of freedom in the presence of interactions is considerably more involved.  Nevertheless, nontrivial examples are known, including massive (bi-)gravity \cite{deRham:2010kj, Hassan:2011zd} and charged massive spin-$\tfrac{3}{2}$ and spin-$2$ fields in constant electromagnetic backgrounds \cite{Porrati:2009bs, Buchbinder:2015uea,
Benakli:2023aes, Delplanque:2024xst}. In the latter case, consistency generally requires non-minimal couplings that are non-polynomial in the background field strength. Related approaches based on massive higher-spin gauge symmetry \cite{Zinoviev:1983kh,Pashnev:1989gm,Zinoviev:2001dt}\footnote{See also \cite{Fegebank:2024yft} for the proof of equivalence.} have been used to construct the cubic interactions relevant for Kerr and root-Kerr amplitudes  and to investigate electromagnetic, Yang--Mills and gravitational Compton amplitudes \cite{Cangemi:2022bew,Skvortsov:2023jbn,Cangemi:2023ysz}.

An alternative is the chiral description of massive higher-spin fields \cite{Ochirov:2022nqz},\footnote{The chiral approach for massive fields is a natural generalization of a similar idea for massless fields, which originates from twistor space \cite{Penrose:1965am, Woodhouse:1985id}, and played an important role in constructing theories with massless higher-spin fields (higher-spin gravities), see, e.g., \cite{Krasnov:2021nsq,Sharapov:2022faa,Sharapov:2022awp,Sharapov:2022nps}. } which uses fields carrying only undotted (unprimed) Lorentz spinor indices and makes the physical degrees of freedom manifest. It leads to compact interactions and simple scattering amplitudes for arbitrary spin \cite{Cangemi:2023bpe,Cangemi:2023ysz}.  The simplicity of the chiral formulation comes with a subtlety: parity is not manifest, since parity exchanges the two inequivalent chiral Lorentz representations. Consequently, interactions that are natural in chiral variables need not be parity-invariant. The relation between the conventional symmetric and chiral descriptions has recently been studied through a sequence of intermediate formulations \cite{Delplanque:2024bmn,Delplanque:2024enh}. This provides a useful starting point for understanding how parity constrains chiral higher-spin interactions. In particular, it is important to distinguish interactions that produce the desired parity-invariant three-point amplitudes from the more general set of chiral cubic couplings.

In this paper, we study cubic couplings of two massive chiral fields to a massless Yang--Mills field or a graviton, allowing the massive particles to have different masses and spins. We first construct the independent non-minimal couplings, modulo integrations by parts and free equations of motion, and compute their three-point amplitudes. Requiring these amplitudes to be related by parity gives linear constraints on the interaction coefficients. For equal spins and masses, this extends the analysis of \cite{Cangemi:2023bpe}; we then derive the analogous constraints for unequal masses and spins. Finally, using the intermediate descriptions of massive fields, we rewrite the resulting interactions in a form in which parity is manifest at the level of cubic on-shell amplitudes.

Section~\ref{sec:free} summarizes our conventions for free massive chiral fields. Sections~\ref{sec:YM} and \ref{sec:GR} consider Yang--Mills and gravitational couplings, respectively. Section~\ref{sec:Parity} discusses the parity properties of the resulting interactions. Our spinor-index, spinor-helicity and polarization conventions are collected in Appendices~\ref{app:indices}, \ref{app:spinor-helicity} and \ref{app:polar}.

\section{Free massive chiral fields}
\label{sec:free}

We begin by fixing our conventions in the free theory. In this paper, we work mainly with the chiral approach \cite{Ochirov:2022nqz} for massive fields. We also use intermediate formulations between the chiral and symmetric descriptions \cite{Delplanque:2024bmn}. To describe all these  formulations, we have to consider the splitting of each Lorentz index $\mu$ into a pair of $sl(2,\mathbb{C})$ indices (or \emph{spin} indices) $AA'$ (see appendix \ref{app:indices}). The symmetric approach for a massive spin-$s$ field involves a symmetric traceless rank-$s$ tensor $\Phi_{\mu(s)}\sim\Phi_{A(s),A'(s)}$,\footnote{This holds for bosons. For fermions, we need a pair of such tensors, one with an additional left spinor index, and the other with a right one. In this case, the spin is $s+\tfrac{1}{2}$.} while the chiral one involves a field with only one type of indices $\Phi_{A(2s)}$. Each intermediate approach considers a different balance between primed and unprimed indices, generically involving the field $\Phi_{A(k),A'(\ell)}$ with $k+\ell=2s$. In free theory, these fields satisfy the Klein-Gordon equation and have to be transverse so that the right number of physical degrees of freedom ($2s+1$) propagates;
\begin{align}
\big(\square - m^2\big)\Phi_{A(k),A'(\ell)} = 0 \, , \qquad\qquad \partial^{AA'}\Phi_{A(k),A'(\ell)} = 0 \, .
\end{align}
Recall that the chiral approach involves fields that already have the right number of degrees of freedom, without the need of the transverse constraint. A plane-wave expansion can be written as
\begin{align}
    \Phi_{A(k),A'(\ell)} = \int\!\! \tfrac{\mathrm{d}^3p}{2(2\pi)^3p_0}\Big(\varepsilon_{\text{i}}{}^{\alpha(k+\ell)}_{A(k),A'(\ell)}(p)a_{\alpha(2s)}(p)e^{-ipx} + \varepsilon_{\text{o}}{}^{\alpha(k+\ell)}_{A(k),A'(\ell)}(p)a^{\dagger}_{\alpha(2s)}(p)e^{ipx}\Big)_{\!\! p_0 = \sqrt{\vec{p}^2+m^2}} \, ,
\end{align}
where $\varepsilon_{\text{i}}$ (resp. $\varepsilon_{\text{o}}$) is the polarization tensor of the incoming (resp. outgoing) particle, where $\alpha$ is an $so(3)\cong su(2)$ index, and where the polarization tensors have the following expressions
\besubeqs
\begin{align}
    \varepsilon_{\text{i}}{}^{\alpha(k+\ell)}_{A(k),A'(\ell)}(p) &= m^{-s}\ra{p^{\alpha_1}}_{\!A_1}\cdots\ra{p^{\alpha_k}}_{\!A_k}\rs{p^{\alpha_{k+1}}}_{A'_1}\cdots\rs{p^{\alpha_{k+\ell}}}_{A'_{\ell}} \, , \\
    \varepsilon_{\text{o}}{}^{\alpha(k+\ell)}_{A(k),A'(\ell)}(p) &= (-1)^{k}m^{-s}\ra{p^{\alpha_1}}_{\!A_1}\cdots\ra{p^{\alpha_k}}_{\!A_k}\rs{p^{\alpha_{k+1}}}_{A'_1}\cdots\rs{p^{\alpha_{k+\ell}}}_{A'_{\ell}} \, ,
\end{align}
\esubeqs
where $\ra{p^{\alpha}}_{\!A}$ and $\rs{p^{\alpha}}_{A}$ are defined through the following splitting of the momentum
\begin{align}
    p_{AA'} = i\epsilon_{\alpha\beta}\ \ra{p^{\alpha}}_{\!A}\, \rs{\bar{p}^{\beta}}_{A'} \, .
    \label{eq:p_into_p_pbar_massive}
\end{align}
See appendices \ref{app:spinor-helicity} and \ref{app:polar} for more details. Finally, note that the different approaches can be related, at least at free level, by the following redefinitions of fields
\besubeqs
\label{eq:change_approach_massive}
\begin{align}
    \Phi_{A(k+1),A'(\ell-1)} &:= \sqrt{2}\ m^{-1}\partial_A{}^{A'}\Phi_{A(k),A'(\ell)} \, , \\
    \Phi_{A(k-1),A'(\ell+1)} &:= -\sqrt{2}\ m^{-1}\partial^A{}_{A'}\Phi_{A(k),A'(\ell)} \, ,
\end{align}
\esubeqs
see \cite{Delplanque:2024enh}.


\section{Massive chiral fields interacting with Yang-Mills}
\label{sec:YM}

In this section, we consider the interaction of massive fields of arbitrary spin(s) with a Yang-Mills (massless) field. We focus only on cubic interactions: two massive fields and one massless field, represented by the following Feynman diagram
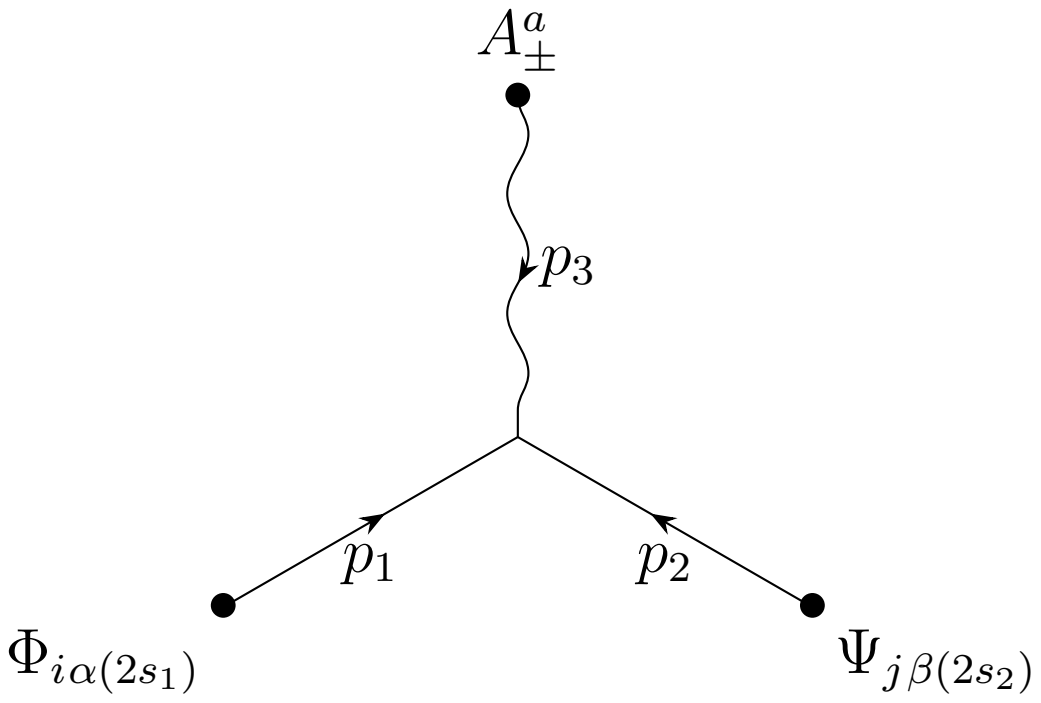
\begin{figure}[h!]
    \centering
    \begin{tikzpicture}[scale=0.75]
        \node[below right] at (3*0.866, -3*0.5) {$\Psi_j{}_{\beta(2s_2)}$} ;
        \draw[midarrow] (3*0.866, -3*0.5) - - (0,0) ;
        \node[below left] at (-3*0.866, -3*0.5) {$\Phi_i{}_{\alpha(2s_1)}$} ;
        \draw[midarrow] (-3*0.866, -3*0.5) - - (0,0) ;
        \node[above] at (3*0, 3*1) {$A^a_{\pm}$} ;
        \draw[midarrowwave] (0, 3) - - (0,0) ;
        \node[below] at (-1.5*0.866, -1.5*0.5) {$p_1$} ;
        \node[below] at (1.5*0.866, -1.5*0.5) {$p_2$} ;
        \node[right] at (1.5*0, 1.5*1) {$p_3$} ;
        \node at (3*0.866, -3*0.5) {$\bullet$} ;
        \node at (-3*0.866, -3*0.5) {$\bullet$} ;
        \node at (3*0, 3*1) {$\bullet$} ;
    \end{tikzpicture}
\end{figure}\\
where $i, j$ are charge/color indices, and $a$ an adjoint gauge index. The massive fields $\Phi$ and $\Psi$ are expressed in the chiral approach, and $A$ is the Yang-Mills field. We consider, as a convention, that all external momenta are taken to be outgoing.

\subsection{Minimal interaction}

We consider two identical massive fields first: $\Psi=\Phi$. The Lagrangian that describes a massive chiral field minimally coupling to the Yang-Mills field is obtained by taking the free Lagrangian and replacing the partial derivatives $\partial_{\mu}$ by covariant derivatives $D_{\mu}^{ij} = \delta^{ij}\partial_{\mu} + gA^{a}_{\mu}t_a^{ij}$, where $A^a_{\mu}$ is a Yang-Mills field and $g$ is a coupling constant. The Lagrangian reads\footnote{We consider the Yang-Mills field on-shell and in the transverse gauge.}
\begin{align}
    \mathcal{L} = \tfrac{1}{2}\Phi^i{}^{A(2s)}\big(\square_{ij}-m^2\big)\Phi^j_{A(2s)} \, ,
\end{align}
where $\square_{ij} \equiv D_{\mu}{}_i{}^kD^{\mu}{}_{kj}$. We will focus on cubic interactions only, so let us neglect higher orders and rewrite the Lagrangian as
\begin{align}
    \mathcal{L} = \tfrac{1}{2}\Phi_i^{A(2s)}\big(\square-m^2\big)\Phi^i_{A(2s)} + \mathcal{L}^{(0)}_{\text{int}} \, , \qquad \text{ where } \quad \mathcal{L}^{(0)}_{\text{int}} := g\Phi_i^{A(2s)}t_a^{ij}A^a_{\mu}\partial^{\mu}\Phi_{j}{}_{A(2s)} \, ,
    \label{eq:L_YM_minimal}
\end{align}
where $\square \equiv \partial_{\mu}\partial^{\mu}$. Let us calculate the corresponding three-point amplitude $\mathcal{A}^{(0)}(1_{\alpha(2s)},2^{\beta(2s)}, 3^{\pm})$. Note that we used the label of the momenta as arguments of the amplitude. We have
\begin{align}
    \mathcal{A}^{(0)}(1_{\alpha(2s)},2^{\beta(2s)}, 3^{\pm}) = \tfrac{2gt^a_{ij}}{m^{2s}}\lra{1_{\alpha}2^{\beta}}^{2s}p_1\cdot\varepsilon_3^{\pm} \, ,
    \label{eq:ampl_YM_minimal}
\end{align}
where we adopted the notation: $p_n{}_{AA'} =: i\ra{n_{\alpha}}_{\!A}\rs{n^{\alpha}}_{A'}$, and we used the conservation of total momentum and transversality. Now, let us check if the theory is parity-invariant at this level. An amplitude is parity-even only if
\begin{align}
    \mathcal{A}(1_{\alpha(2s)},2^{\beta(2s)}, 3^{-}) = \mathcal{A}(1_{\alpha(2s)},2^{\beta(2s)}, 3^{+})_{\substack{\ra{\text{ }} \leftrightarrow \ls{\text{ }} \\ +\leftrightarrow -}} \, .
\end{align}
We easily see that this is not true here. Therefore, the theory of a massive chiral spin-$s$ field minimally interacting via a Yang-Mills field is not parity-invariant.\footnote{In the particular case where $s=0$, the minimal interaction is parity-invariant, and does not need the non-minimal corrections.}


\subsection{First order non-minimal interaction}

Let us construct the most general first order non-minimal interaction term for a massive spin $s$ field interacting with a massless Yang-Mills one. For a non-minimal interaction to be gauge invariant, it is convenient to use the gauge-covariant field-strength
\begin{align}
    F_{\mu\nu} := \partial_{\mu}A_{\nu} - \partial_{\nu}A_{\mu} + g[A_{\mu},A_{\nu}] \, ,
\end{align}
where $A_{\mu} \equiv A_{\mu}^a t_a$. The anti-symmetry of the indices of this object allows us, in terms of $sl(2,\mathbb{C})$ indices, to decompose it as
\begin{align}
    F_{AA',BB'} = F_{A'B'}\epsilon_{AB} - F_{AB}\epsilon_{A'B'} \, ,
\end{align}
where, considering only the linear part because we focus on the cubic interaction $\Phi\Phi A$ here, the expressions of $F_{AB}$ and $F_{A'B'}$ (which appear in the chiral formulations of the Yang-Mills field \cite{Chalmers:1996rq}) in terms of the symmetric approach field are
\begin{align}
    F_{AB} = \partial {}_{(A}{}^{A'}A_{B),A'} \qquad \qquad \text{ and } \qquad \qquad F_{A'B'} = -\partial {}^A{}_{(A'}A_{A,B')} \, .
\end{align}
Note that $F_{AB}$ holds only the polarization $\varepsilon^-$ and $F_{A'B'}$ only $\varepsilon^+$, which are
\begin{align}
    \varepsilon^-_{AA}(p_3) = \ra{3}_{\!A}\ra{3}_{\!A} \qquad \qquad \text{ and } \qquad \qquad \varepsilon^+_{A'A'}(p_3) = \rs{3}_{A'}\rs{3}_{A'} \, .
\end{align}
Note that, schematically, we may write $F^-$ and $F^+$ to refer to $F_{AB}$ and $F_{A'B'}$ respectively, also named as the self-dual and anti-self dual parts of $F_{\mu\nu}$. Finally, the equations of motion for the Yang-Mills field together with Bianchi identities are
\begin{align}
    D{}^A{}_{A'}F_{AA} = 0 \qquad \qquad \text{ and } \qquad \qquad D{}_A{}^{A'}F_{A'A'} = 0 \, .
    \label{eq:YM_chiral_EOM}
\end{align}
We can construct all the first order non-minimal terms now.

\subsubsection{Self-dual part of the interaction}

The most general cubic term is schematically
\begin{align}
    \partial\cdots\partial\ \Phi\;\partial\cdots\partial F^-\;\partial\cdots\partial\ \Phi \, .
\end{align}
We now eliminate equivalent structures as follows. We will find all possible non-equivalent terms for each number of derivatives and then take all possible numbers of derivatives. Therefore, let us consider a generic number of derivatives.
\begin{itemize}
    \item Integration by parts in the action allows us to avoid derivatives acting on $F$.
    \item All objects except derivatives have only unprimed indices. Therefore, the primed indices of the derivatives have to be contracted between them.
    \item Two derivatives that have one index contracted and act on the same field reduce to $m^2$. Such terms should be avoided as redundant. Therefore, the same number of derivatives acts on each of the two fields of the generic interaction term, with primed indices contracted from one side to the other. Moreover, the unprimed indices cannot be contracted within the same side. Therefore, because derivatives commute (we consider only cubic interaction), all unprimed indices of the derivatives of each side are symmetrized. The most general ansatz can now be written as
    \begin{align}
        \partial_{AA'}\cdots\partial_{AA'}\Phi_{B(2s)}F_{CC}\partial {}_D{}^{A'}\cdots\partial {}_D{}^{A'}\Phi_{E(2s)} \, ,
    \end{align}
    where we still have to look at contractions of all the remaining free indices. Let us now continue with this more restrictive ansatz.
    \item An index of a derivative cannot be contracted with an index of $F^-$. Indeed, considering this case and using integration by parts leads to two terms: one is proportional to Yang-Mills equations of motion \eqref{eq:YM_chiral_EOM} and the other one contains two contracted derivatives on the same side, reducing the number of derivatives (not considered here).
    \item We saw that the primed index of each derivative is contracted with the corresponding index of a derivative acting on the other field. Nevertheless, the unprimed index cannot. Indeed, let us consider one derivative that has its two indices contracted with derivatives in the other side, we have
    \begin{align}
        \partial_{AA'}\Phi\ F^-\ \partial^{AA'}\Phi \qquad \text{ or } \qquad \partial_{\bullet B'}\partial_{AA'}\Phi\ F^-\ \partial^{AB'}\partial {}_{\bullet}{}^{A'}\Phi \, .
    \end{align}
    In terms of momenta in the three-point amplitude, these derivatives become
    \begin{align}
        p_1{}_{AA'}p_2{}^{AA'} \equiv p_1\cdot p_2 \qquad \text{ or } \qquad p_1{}_{\bullet B'}p_1{}_{AA'}p_2{}_{\bullet}{}^{A'}p_2{}^{A}{}_{\bullet} \, .
    \end{align}
    By using the Fierz identity on the primed indices of the second case, we get
    \begin{align}
        p_1{}_{\bullet B'}p_1{}_{AA'}p_2{}_{\bullet}{}^{A'}p_2{}^{AB'} &= -p_1{}_{\bullet B'}p_1{}_{A}{}^{B'}p_2{}_{\bullet A'}p_2{}^{AA'} - p_1{}_{\bullet B'}p_1{}_{A}{}^{A'}p_2{}_{\bullet}{}^{B'}p_2{}^{A}{}_{A'} \notag \\
        &= c_{\bullet\bullet}\ m_1^2m_2^2 + p_1{}_{\bullet B'}p_2{}_{\bullet}{}^{B'}p_1\cdot p_2 \, ,
    \end{align}
    where $c_{\bullet\bullet}$ is an irrelevant coefficient. Note that for now, $m_1=m_2=:m$. As previously, we do not consider derivatives that can be reduced to factors of $m$. Therefore, in both cases, we get $p_1\cdot p_2$. However, momentum conservation implies
    \begin{align}
        p_1 + p_2 + p_3 = 0 \quad \Rightarrow\quad (p_1 + p_2)^2 = p_3^2=0 \quad \Leftrightarrow \quad p_1\cdot p_2 = \tfrac{1}{2}(m_1^2+m_2^2) \, .
    \end{align}
    Therefore, it also reduces the number of derivatives, leading to a term that we do not consider. Consequently, the unprimed indices of each derivative cannot be contracted with the one of another derivative. The ansatz is then updated to
    \begin{align}
        \partial_{A(k),A'(k)}\Phi_{B(2s)}F_{AA}\partial {}_{A(k),}{}^{A'(k)}\Phi_{C(2s)} \, ,
    \end{align}
    where $\partial_{A(k),A'(k)} := \partial_{AA'} \cdots\partial_{AA'}$ with $k$ derivatives, and the free indices of all derivatives and $F^-$ are symmetrized. Regarding all the remaining allowed contractions between still free indices, we have that $k \in \bbl 0, 2s-1 \bbr$. Therefore, there are $2s-k-1$ contractions between the indices of the fields $\Phi$. 
    \item Therefore, now we have to look at all possible contractions between the indices $A$ and $B$ in
    \begin{align}
        \partial_{A(k),A'(k)}\Phi_{B(k+1)C(2s-k-1)}F_{AA}\partial {}_{A(k),}{}^{A'(k)}\Phi_{B(k+1)}{}^{C(2s-k-1)} \, .
    \end{align}
    However, because all $A$ indices are symmetrized and all $B$ indices are symmetrized too, there is only one inequivalent way to contract all $B$'s with all $A$'s. Let us choose that each derivative contracts its indices on the field on which it acts, and that $F^-$ contracts one index on each field. 
\end{itemize}
The most general first order non-minimal interaction for a chiral massive spin-$s$ field via a massless Yang-Mills field, with helicity ``$-$", is obtained by summing over the number of derivatives of the ansatz we just constructed. It reads
\begin{align}
    \mathcal{L}_{\text{int}}^{(1)-} = \sum_{k=0}^{2s-1}\alpha_{k}\big(\tfrac{2}{m^2}\big)^kD_{A(k),A'(k)}\Phi^{A(k+1)C(2s-k-1)}F{}_A{}^BD^{B(k),A'(k)}\Phi_{B(k+1)C(2s-k-1)} \, ,
    \label{eq:L_YM_first-}
\end{align}
where covariant derivatives $D_{AA'}$ have been written to preserve gauge invariance, even if only $D_{AA'} = \partial_{AA'}$ contributes at the cubic level, where $D_{A(k),A'(k)} := D_{AA'}\cdots D_{AA'}$, and where $\alpha_k$ are arbitrary coefficients. The corresponding three-point amplitude $\mathcal{A}^{(1)-}(1_{\alpha(2s)}, 2^{\beta(2s)}, 3^-)$ is
\begin{align}
    \mathcal{A}^{(1)-}(1_{\alpha(2s)}, 2^{\beta(2s)}, 3^-) = \tfrac{2it^a_{ij}}{m^{2s}}\lra{1_{\alpha}3}\lra{2^{\beta}3}\sum_{k=0}^{2s-1}\alpha_{k}(-1)^k\lra{1_{\alpha}2^{\beta}}^{2s-k-1}\lrs{2^{\beta}1_{\alpha}}^{k} \, ,
    \label{eq:ampl_YM_first-}
\end{align}
where we carefully used our conventions.

\subsubsection{Anti-self-dual part of the interaction}

Because $F_{A'B'}$ is symmetric and the other primed indices are on derivatives, $F_{A'B'}$ is contracted with $\partial_{A}{}^{A'}\partial_{B}{}^{B'}$. Due to the equations of motion \eqref{eq:YM_chiral_EOM}, these derivatives cannot act on $F^+$. Let us note $\partial^1$ and $\partial^2$ derivatives that act, respectively, on the field on the left-hand side and on the right-hand side. Integration by parts in the action gives schematically
\begin{align}
    F_{A'B'}\partial^1_{A}{}^{A'}\partial^2_{B}{}^{B'} = -F_{A'B'}\partial^1_{A}{}^{A'}\partial^1_{B}{}^{B'} = F_{A'B'}\partial^2_{A}{}^{A'}\partial^1_{B}{}^{B'} \, .
\end{align}
We then deduce that the side on which the derivatives act does not matter and also that $\mathcal{F}_{AB} := F_{A'B'}\partial_{A}{}^{A'}\partial_{B}{}^{B'}$ is symmetric under $A\leftrightarrow B$. Besides, because we consider a fixed number of derivatives (and then we run over all possible numbers of derivatives), we do not consider configurations where the number of derivatives reduces (e.g. by a contraction that leads to an $m^2$ factor). Therefore, because $\partial^{A}{}_{A'}\mathcal{F}_{AA}$ leads to terms that are redundant to consider for the most general cubic interaction, we can consider that
\begin{align}
    \partial^{A}{}_{A'}\mathcal{F}_{AA} = 0 \, ,
\end{align}
which looks like the equations of motion \eqref{eq:YM_chiral_EOM}. Therefore, all the points that justify the ansatz \eqref{eq:L_YM_first-} remain true here with $\mathcal{F}$ in the role of $F^-$. The most general first order non-minimal interaction for a chiral massive spin-$s$ field via a massless Yang-Mills field with helicity ``$+$" is therefore
\begin{align}
    \mathcal{L}_{\text{int}}^{(1)+} = \sum_{\ell=0}^{2s-1}\beta_{\ell}\big(\tfrac{2}{m^2}\big)^{\ell+1}D^{A(\ell+1),A'(\ell+1)}\Phi_{A(\ell+1)C(2s-\ell-1)}F{}_{A'}{}^{B'}D_{B(\ell+1),B'A'(\ell)}\Phi^{B(\ell+1)C(2s-\ell-1)} \, ,
    \label{eq:L_YM_first+}
\end{align}
where, as previously, we wrote covariant derivatives to preserve the gauge invariance, and where $\beta_{\ell}$ are arbitrary coefficients. The corresponding three-point amplitude $\mathcal{A}^{(1)+}(1_{\alpha(2s)}, 2^{\beta(2s)}, 3^+)$ is
\begin{align}
    \mathcal{A}^{(1)+}(1_{\alpha(2s)}, 2^{\beta(2s)}, 3^+) = \tfrac{2it^a_{ij}}{m^{2s}}\lrs{3\ 1_{\alpha}}\lrs{3\ 2^{\beta}}\sum_{\ell=0}^{2s-1}\beta_{\ell}(-1)^{\ell+1}\lrs{1_{\alpha}2^{\beta}}^{\ell}\lra{2^{\beta}1_{\alpha}}^{2s-\ell-1} \, .
    \label{eq:ampl_YM_first+}
\end{align}

\subsubsection{Parity}

Let us imposed parity invariance at the level of three-point amplitudes in order to find all theories of a chiral massive spin-$s$ field first order non-minimally interacting via a Yang-Mills massless field. The most general theory without imposing parity is described by the Lagrangian
\begin{align}
    \mathcal{L} = \tfrac{1}{2}\Phi_i^{A(2s)}\big(\square-m^2\big)\Phi^i_{A(2s)} + \mathcal{L}^{(0)}_{\text{int}} + \mathcal{L}^{(1)-}_{\text{int}} + \mathcal{L}^{(1)+}_{\text{int}} \, ,
\end{align}
where $\mathcal{L}^{(0)}_{\text{int}}$, $\mathcal{L}^{(1)-}_{\text{int}}$ and $\mathcal{L}^{(1)+}_{\text{int}}$ are respectively defined in equations \eqref{eq:L_YM_minimal}, \eqref{eq:L_YM_first-} and \eqref{eq:L_YM_first+}. The corresponding three-point amplitudes are
\besubeqs
\begin{align}
    \mathcal{A}(1_{\alpha(2s)},2^{\beta(2s)}, 3^{+}) &= \mathcal{A}^{(0)}(1_{\alpha(2s)},2^{\beta(2s)}, 3^{+}) + \mathcal{A}^{(1)+}(1_{\alpha(2s)},2^{\beta(2s)}, 3^{+}) \, , \\
    \mathcal{A}(1_{\alpha(2s)},2^{\beta(2s)}, 3^{-}) &= \mathcal{A}^{(0)}(1_{\alpha(2s)},2^{\beta(2s)}, 3^{-}) + \mathcal{A}^{(1)-}(1_{\alpha(2s)},2^{\beta(2s)}, 3^{-}) \, ,
\end{align}
\esubeqs
where $\mathcal{A}^{(0)}(1_{\alpha(2s)},2^{\beta(2s)}, 3^{\pm})$, $\mathcal{A}^{(1)-}(1_{\alpha(2s)},2^{\beta(2s)}, 3^{-})$ and $\mathcal{A}^{(1)+}(1_{\alpha(2s)},2^{\beta(2s)}, 3^{+})$ are respectively defined in equations \eqref{eq:ampl_YM_minimal}, \eqref{eq:ampl_YM_first-} and \eqref{eq:ampl_YM_first+}. For the theory to be parity-invariant at this level, we have to impose that
\begin{align}
    &\mathcal{A}(1_{\alpha(2s)},2^{\beta(2s)}, 3^{-}) = \mathcal{A}(1_{\alpha(2s)},2^{\beta(2s)}, 3^{+})_{\substack{\ra{\ }\leftrightarrow\ls{\ } \\ +\leftrightarrow -}} \notag \\
    \Leftrightarrow \quad &g\ p_1\cdot\varepsilon_3^{-}\big(\lra{1_{\alpha}2^{\beta}}^{2s} - \lrs{2^{\beta}1_{\alpha}}^{2s}\big) \notag \\
    &\qquad\qquad + i\lra{1_{\alpha}3}\lra{2^{\beta}3}\sum_{k=0}^{2s-1}\big(\alpha_{k} + \beta_{2s-k-1}\big)(-1)^k\lra{1_{\alpha}2^{\beta}}^{2s-k-1}\lrs{2^{\beta}1_{\alpha}}^{k}=0 \notag \\
    \Leftrightarrow \quad &g\ p_1\cdot\varepsilon_3^{-}\big(\lra{1_{\alpha}2^{\beta}} - \lrs{2^{\beta}1_{\alpha}}\big)\sum_{k=0}^{2s-1}\lra{1_{\alpha}2^{\beta}}^{2s-k-1}\lrs{2^{\beta}1_{\alpha}}^{k} \notag \\
    & \qquad\qquad + i\lra{1_{\alpha}3}\lra{2^{\beta}3}\sum_{k=0}^{2s-1}\big(\alpha_{k} + \beta_{2s-k-1}\big)(-1)^k\lra{1_{\alpha}2^{\beta}}^{2s-k-1}\lrs{2^{\beta}1_{\alpha}}^{k}=0 \notag \\
    \Leftrightarrow \quad &i\lra{1_{\alpha}3}\lra{2^{\beta}3}\sum_{k=0}^{2s-1}\big(\alpha_{k} +(-1)^{k}g + \beta_{2s-k-1}\big)\lra{1_{\alpha}2^{\beta}}^{2s-k-1}\lrs{1_{\alpha}2^{\beta}}^{k}=0 \notag \\
    \Leftrightarrow \quad &\boxed{\alpha_{k} = -(-1)^{k}g - \beta_{2s-k-1}} \, , \quad \forall k\in \bbl 0, 2s-1 \bbr \, ,
    \label{eq:result_coef_YM}
\end{align}
where, for the third equality, we used the following algebraic identity
\begin{align}
    a^n - b^n = (a-b)\sum_{k=0}^{n-1}a^{n-k-1}b^{k} \, ,
    \label{eq:algebraic_property_1}
\end{align}
and where, for the fourth equality, we used the property
\begin{align}
    p_1\cdot\varepsilon_3^{-}\big(\lra{1_{\alpha}2^{\beta}} - \lrs{2^{\beta}1_{\alpha}}\big) = i\lra{1_{\alpha}3}\lra{2^{\beta}3} \, ,
    \label{eq:property_amplitudes}
\end{align}
which we shall prove in the appendix \ref{app:proof_polar}.

The result \eqref{eq:result_coef_YM} gives the values of the coefficients of the first order non-minimal interaction terms so that the theory is parity-invariant. In other words, it gives all the parity-invariant theories within the class considered here. In particular, it shows that we can have a parity-invariant theory with only $F^+$ or only $F^-$ and the minimal interaction. Note that if all $\beta$'s are zero, we recover the result of \cite{Cangemi:2023bpe}. Besides, we understand that the full set of non-minimal interactions cannot reproduce all minimal amplitudes, but the non-parity-invariant part of the minimal amplitudes can be canceled by non-minimal interaction. We will discuss this later.


\subsection{First order interaction for two different masses}

Let us consider now a three-point amplitude involving one massless Yang-Mills particle and two massive particles of different masses. For this, we have to consider a Lagrangian with two massive fields with different masses. The free part of each field is independent of the other one. Therefore, there is no minimal interaction that links them. Let us consider the first order non-minimal interaction terms, constructed with $F_{AB}$ and $F_{A'B'}$. All the arguments that allowed one to construct the ansatz for the same masses case remain true here, so we can directly write the ansatz
\besubeqs
\label{eq:L_YM_diff_mass_first}
\begin{align}
    \mathcal{L}_{m_{1,2}}^{(1)-} &= \sum_{k=0}^{2s-1}\gamma_{k}\big(\tfrac{2}{m_1m_2}\big)^kD_{A(k),A'(k)}\Phi^{A(k+1)C(2s-k-1)}F{}_A{}^BD^{B(k),A'(k)}\Psi_{B(k+1),C(2s-k-1)} \, , 
    \label{eq:L_YM_diff_mass_first-} \\
    \mathcal{L}_{m_{1,2}}^{(1)+} &= \sum_{\ell=0}^{2s-1}\zeta_{\ell}\big(\tfrac{2}{m_1m_2}\big)^{\ell+1}D^{A(\ell+1),A'(\ell+1)}\Phi_{A(\ell+1)C(2s-\ell-1)}F{}_{A'}{}^{B'}D_{B(\ell+1),B'A'(\ell)}\Psi^{B(\ell+1)C(2s-\ell-1)} \, ,
    \label{eq:L_YM_diff_mass_first+}
\end{align}
\esubeqs
where $\gamma_{k}$ and $\zeta_{\ell}$ are arbitrary coefficients and where $\Phi$ is the field that describes the particle of mass $m_1$ and $\Psi$ is the field for the particle of mass $m_2$. The corresponding three-point amplitudes are then
\besubeqs
\begin{align}
    \mathcal{A}^{m_{1,2}}(1_{\alpha(2s)}, 2^{\beta(2s)}, 3^-) &= \tfrac{it^a_{ij}}{m_1^{s}m_2^{s}}\lra{1_{\alpha}3}\lra{2^{\beta}3}\sum_{k=0}^{2s-1}\gamma_{k}\lra{1_{\alpha}2^{\beta}}^{2s-k-1}\lrs{1_{\alpha}2^{\beta}}^{k} \, ,
    \label{eq:ampl_YM_diff_mass_first-} \\
    \mathcal{A}^{m_{1,2}}(1_{\alpha(2s)}, 2^{\beta(2s)}, 3^+) &= \tfrac{-it^a_{ij}}{m_1^{s}m_2^{s}}\lrs{3\ 1_{\alpha}}\lrs{3\ 2^{\beta}}\sum_{\ell=0}^{2s-1}\zeta_{\ell}\lrs{2^{\beta}1_{\alpha}}^{\ell}\lra{2^{\beta}1_{\alpha}}^{2s-\ell-1} \, .
    \label{eq:ampl_YM_diff_mass_first+}
\end{align}
\esubeqs

\subsubsection{Parity}

For this interaction to be parity-invariant, we need to impose
\begin{align}
    &\mathcal{A}^{m_{1,2}}(1_{\alpha(2s)}, 2^{\beta(2s)}, 3^-) = \mathcal{A}^{m_{1,2}}(1_{\alpha(2s)}, 2^{\beta(2s)}, 3^+)_{\substack{\ra{\ } \leftrightarrow \ls{\ } \\ + \leftrightarrow -}} \notag \\
    \Leftrightarrow \quad &-\lra{1_{\alpha}3}\lra{2^{\beta}3}\sum_{k=0}^{2s-1}\gamma_{k}\lra{1_{\alpha}2^{\beta}}^{2s-k-1}\lrs{1_{\alpha}2^{\beta}}^{k} = \lra{1_{\alpha}3}\lra{2^{\beta}3}\sum_{\ell=0}^{2s-1}\zeta_{\ell}\lra{1_{\alpha}2^{\beta}}^{\ell}\lrs{1_{\alpha}2^{\beta}}^{2s-\ell-1} \notag \\
    \Leftrightarrow \quad &\sum_{k=0}^{2s-1}(\gamma_{k} + \zeta_{2s-k-1})\lra{1_{\alpha}2^{\beta}}^{2s-k-1}\lrs{1_{\alpha}2^{\beta}}^{k} = 0 \notag \\
    \Leftrightarrow \quad &\boxed{\gamma_{k} = -\zeta_{2s-k-1}} \, , \quad \forall k\in \bbl 0, 2s-1 \bbr \, .
    \label{eq:result_coeff_YM_masses}
\end{align}
Here we found all parity-invariant cubic interactions for two different massive particles of same spin with a Yang-Mills field.

\newpage
\subsection{First order interaction for two different spins}

We can generalize this to the case of two particles of different spins (and masses) that interact via the Yang-Mills field. All the arguments that allowed us to construct the most general ansatz \eqref{eq:L_YM_first-} still remain true here. Note that a difference here could come from a constraint due to the spin structure: for example, in the choice of where indices of $F$ or of derivatives can contract. Because there is a freedom for that, it is more convenient here to contract the indices of $F^-$ (or $\mathcal{F}$) on the field that has the highest spin, then contract the indices of derivatives on the field on which they act, and finally add derivatives to contract with all the remaining free indices of the highest-spin field. The ansatz are therefore
\besubeqs
\label{eq:L_YM_diff_spin_first}
\begin{align}
    \mathcal{L}_{s_{1,2}}^{(1)-}\! &= \tfrac{1}{m_2^{\tilde{s}-1}}\sum_{k=\tilde{s}-1}^{s_1 + s_2 - 1}\eta_{k}\big(\tfrac{\sqrt{2}}{m_1}\big)^k\big(\tfrac{\sqrt{2}}{m_2}\big)^{k+1-\tilde{s}}D_{A(k),A'(k)}\Phi^{A(2s_1)}F{}_{AA} \notag \\[-2mm]
    &\hspace{5.5cm} D^{B(k+1-\tilde{s})}{}_{A(\tilde{s}-1),}{}^{A'(k)}\Psi_{B(k+1-\tilde{s})A(s_1+s_2-k-1)} \, , 
    \label{eq:L_YM_diff_spin_first-} \\
    \mathcal{L}_{s_{1,2}}^{(1)+}\! &= \tfrac{1}{m_2^{\tilde{s}-1}}\sum_{\ell=\tilde{s}-1}^{s_1 + s_2 - 1}\lambda_{\ell}\big(\tfrac{\sqrt{2}}{m_1}\big)^{\ell+2}\big(\tfrac{\sqrt{2}}{m_2}\big)^{\ell+1-\tilde{s}}D^{A(\ell+2),A'(\ell+2)}\Phi_{A(2s_1)}F{}_{A'A'} \notag \\[-2mm]
    &\hspace{5.8cm} D_{B(\ell+1-\tilde{s})}{}^{A(\tilde{s}-1)}{}_{,A'(\ell)}\Psi^{B(\ell+1-\tilde{s})A(s_1+s_2-\ell-1)} ,
    \label{eq:L_YM_diff_spin_first+}
\end{align}
\esubeqs
where $\eta_{k}$ and $\lambda_{\ell}$ are arbitrary coefficients and where $\tilde{s} := s_1-s_2$, where $s_1>s_2$. Note that $\tilde{s}$ is an integer, even for fermions. The corresponding three-point amplitudes are then
\besubeqs
\begin{align}
    \mathcal{A}^{-} &= \tfrac{-it^a_{ij}}{m_1^{s_1}m_2^{s_1-1}}\lra{1_{\alpha}3}^2\lra{1_{\alpha}2^{\gamma}}^{\tilde{s}-1}\lrs{1_{\alpha}2_{\gamma}}^{\tilde{s}-1}\sum_{k=\tilde{s}-1}^{s_1 + s_2 - 1}\eta_{k}\lra{1_{\alpha}2^{\beta}}^{s_1+s_2-k-1}\lrs{1_{\alpha}2^{\beta}}^{k+1-\tilde{s}} \, , 
    \label{eq:ampl_YM_diff_spin_first-} \\
    \mathcal{A}^{+} &= \tfrac{-it^a_{ij}}{m_1^{s_1}m_2^{s_1-1}}\lrs{3\ 1_{\alpha}}^2\lra{2_{\gamma}1_{\alpha}}^{\tilde{s}-1}\lrs{2^{\gamma}1_{\alpha}}^{\tilde{s}-1}\sum_{\ell=\tilde{s}-1}^{s_1 + s_2 - 1}\lambda_{\ell}\lra{2^{\beta}1_{\alpha}}^{s_1+s_2-\ell-1}\lrs{2^{\beta}1_{\alpha}}^{\ell+1-\tilde{s}} \, ,
    \label{eq:ampl_YM_diff_spin_first+}
\end{align}
\esubeqs
where $\mathcal{A}^{-} := \mathcal{A}^{s_{1,2}}(1_{\alpha(2s_1)}, 2^{\beta(2s_2)}, 3^-)$ and $\mathcal{A}^{+} := \mathcal{A}^{s_{1,2}}(1_{\alpha(2s_1)}, 2^{\beta(2s_2)}, 3^+)$.

\subsubsection{Parity}

For this interaction to be parity-invariant, we need to impose
\begin{align}
    &\mathcal{A}^{s_{1,2}}(1_{\alpha(2s_1)}, 2^{\beta(2s_2)}, 3^-) = \mathcal{A}^{s_{1,2}}(1_{\alpha(2s_1)}, 2^{\beta(2s_2)}, 3^+)_{\substack{\ra{\ } \leftrightarrow \ls{\ } \\ + \leftrightarrow -}} \notag \\
    \Leftrightarrow \quad &\sum_{k=\tilde{s}-1}^{s_1 + s_2 - 1}\eta_{k}\lra{1_{\alpha}2^{\beta}}^{s_1+s_2-k-1}\lrs{1_{\alpha}2^{\beta}}^{k+1-\tilde{s}} = (-1)^{\tilde{s}-1}\sum_{\ell=\tilde{s}-1}^{s_1 + s_2 - 1}\lambda_{\ell}\lra{1_{\alpha}2^{\beta}}^{\ell+1-\tilde{s}}\lrs{1_{\alpha}2^{\beta}}^{s_1+s_2-\ell-1} \notag \\
    \Leftrightarrow \quad &\sum_{k=\tilde{s}-1}^{s_1 + s_2 - 1}\eta_{k}\lra{1_{\alpha}2^{\beta}}^{s_1+s_2-k-1}\lrs{1_{\alpha}2^{\beta}}^{k+1-\tilde{s}} = (-1)^{\tilde{s}-1}\sum_{k=\tilde{s}-1}^{s_1+s_2-1}\lambda_{2s_1-k-2}\lra{1_{\alpha}2^{\beta}}^{s_1+s_2-k-1}\lrs{1_{\alpha}2^{\beta}}^{k+1-\tilde{s}} \notag \\    
    \Leftrightarrow \quad 
    &\boxed{\eta_{k} = (-1)^{\tilde{s}-1}\lambda_{2s_1-k-2}} \, , \quad \forall k\in \bbl s_1-s_2-1, s_1+s_2-1 \bbr \, .
    \label{eq:result_coeff_YM_spins}
\end{align}
where we used \eqref{eq:parity_on_little_group_indices}. Here we found all parity-invariant cubic interactions for two different massive particles of different spins with a Yang-Mills field.


\section{Massive chiral fields interacting with gravity}
\label{sec:GR}

We now consider the interaction of massive fields of arbitrary spin(s) with a graviton (massless) field. As previously, we focus on cubic interactions: two massive and one massless fields, represented by the following Feynman diagram
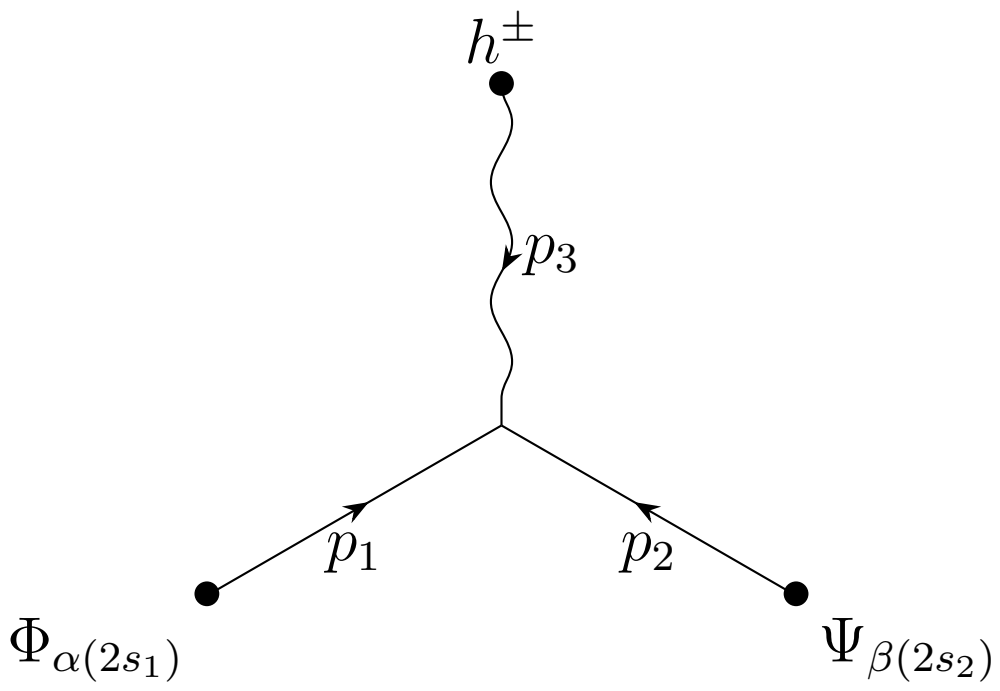
\begin{figure}[h!]
    \centering
    \begin{tikzpicture}[scale=0.75]
        \node[below right] at (3*0.866, -3*0.5) {$\Psi_{\beta(2s_2)}$} ;
        \draw[midarrow] (3*0.866, -3*0.5) - - (0,0) ;
        \node[below left] at (-3*0.866, -3*0.5) {$\Phi_{\alpha(2s_1)}$} ;
        \draw[midarrow] (-3*0.866, -3*0.5) - - (0,0) ;
        \node[above] at (3*0, 3*1) {$h^{\pm}$} ;
        \draw[midarrowwave] (3*0, 3*1) - - (0,0) ;
        \node[below] at (-1.5*0.866, -1.5*0.5) {$p_1$} ;
        \node[below] at (1.5*0.866, -1.5*0.5) {$p_2$} ;
        \node[right] at (1.5*0, 1.5*1) {$p_3$} ;
        \node at (3*0.866, -3*0.5) {$\bullet$} ;
        \node at (-3*0.866, -3*0.5) {$\bullet$} ;
        \node at (3*0, 3*1) {$\bullet$} ;
    \end{tikzpicture}
\end{figure}\\
where all external momenta are taken to be outgoing. The massive fields $\Phi$ and $\Psi$ are expressed in the chiral formulation, and $h$ is the graviton field.


\subsection{Minimal interaction}

Let us consider first two identical massive fields for the interaction: $\Psi=\Phi$. In order to construct a minimally interacting theory, we start with the free theory and, in the case of gravitational interaction, we replace partial derivatives $\partial_{\mu}$ by covariant derivatives $\nabla_{\!\mu}$, the scalar products are made with a general metric $g_{\mu\nu}$ instead of the Minkowski metric $\eta_{\mu\nu}$, and the Lagrangian takes a factor of $\sqrt{-\det(g_{\mu\nu})}$, simply written $\sqrt{-g}$, so that the action remains diffeomorphism-invariant. The covariant derivative on a tensor invokes the spin-connection $\omega_{\mu}{}^{ab}$ as
\begin{align}
    \nabla_{\!\mu}V^a = \partial_{\mu}V^a + \omega_{\mu}{}^{a}{}_{b}V^b \, ,
    \label{eq:covariant_der_tensor}
\end{align}
where Latin indices $a$, $b$, etc. are indices of tensors that live in the local flat Lorentz frame, which are related to spacetime tensors via $e_{\mu}{}^a$ matrices, called \emph{vierbein}, defined by
\begin{align}
    g_{\mu\nu} = e_{\mu}{}^ae_{\nu}{}^b\eta_{ab} \, .
\end{align}
The inverse matrix is $e^{\mu}{}_a$. We can now change the Lorentz indices $a$ to $sl(2,\mathbb{C})$ indices $AA'$, making it possible to treat spinors in curved spacetimes. Because the spin-connection $\omega_{\mu}{}^{ab}$ is anti-symmetric on the exchange of $a$ and $b$, it can be decomposed, in the $sl(2,\mathbb{C})$ formulation, as
\begin{align}
    \omega_{\mu}{}^{ab} \to \omega_{\mu}{}^{AA'BB'} = \omega_{\mu}{}^{AB}\epsilon^{A'B'} + \omega_{\mu}{}^{A'B'}\epsilon^{AB} \, ,
\end{align}
where $\omega_{\mu}{}^{AB}$ and $\omega_{\mu}{}^{A'B'}$ are now symmetric on their $sl(2,\mathbb{C})$ indices. Therefore, from \eqref{eq:covariant_der_tensor}, we can deduce the action of a covariant derivative on a spin-tensor
\begin{align}
    \nabla_{\!\mu}V^A = \partial_{\mu}V^A + \omega_{\mu}{}^{AB}V_{B} \qquad \text{ , } \qquad \nabla_{\!\mu}V^{A'} = \partial_{\mu}V^{A'} + \omega_{\mu}{}^{A'B'}V_{B'} \, .
\label{eq:covariant_der_spin-tensor}
\end{align}

With this, we have what we need for writing the Lagrangian describing a massive spin-$s$ field, in the chiral formulation, minimally interacting with gravity. In the free case, we have
\begin{align}
    \mathcal{L} = \tfrac{1}{2}\Phi^{A(2s)}\big(\partial_{\mu}\partial^{\mu}-m^2\big)\Phi_{A(2s)} = -\tfrac{1}{2}\partial_{\mu}\Phi^{A(2s)}\partial_{\nu}\Phi_{A(2s)}\eta^{\mu\nu} - \tfrac{1}{2}m^2\Phi^{A(2s)}\Phi_{A(2s)} \, .
\end{align}
Therefore, adding the minimal interaction leads to
\begin{align}
    \mathcal{L} = -\tfrac{1}{2}\sqrt{-g}\ \nabla_{\!\mu}\Phi^{A(2s)}\nabla_{\!\nu}\Phi_{A(2s)}g^{\mu\nu} - \tfrac{1}{2}\sqrt{-g}\ m^2\Phi^{A(2s)}\Phi_{A(2s)} \, .
    \label{eq:L_GR_minimal_full}
\end{align}
Because we focus only on cubic interactions here, we have to look at the perturbation of the gravitational field around a fixed background (which we choose here as the Minkowski spacetime). The first order of the perturbation of the metric $g_{\mu\nu}$ is the graviton field $h_{\mu\nu}$. We have
\besubeqs
\begin{align}
    g_{\mu\nu} &= \eta_{\mu\nu} + \kappa h_{\mu\nu} \, , \\
    g^{\mu\nu} &= \eta^{\mu\nu} - \kappa h^{\mu\nu} + \mathcal{O}(h^2) \, ,
\end{align}
\esubeqs
where $\kappa$ is a coupling constant. In this context, it is convenient to work in the tetrad formulation to describe spinors in a curved spacetime. Then, the gravitational field is encoded in the vierbein $e_{\mu}{}^a$. Therefore, the perturbation of the spacetime around a flat background can be fully expressed in the tetrad formulation instead, as
\begin{align}
    e_{\mu}{}^a &= \tilde{e}_{\mu}{}^a + \kappa \Dot{e}_{\mu}{}^a \, ,
\end{align}
where $\tilde{e}_{\mu}{}^a \equiv \delta_{\mu}^a$ and $\tilde{e}^{\mu}{}_a \equiv \delta^{\mu}_a$. From now on, we work to first order in the perturbation, without specifying it. We can define the vierbein perturbation to be related to the graviton field as
\begin{align}
    \Dot{e}_{\mu}{}^{a} = \tfrac{1}{2}\tilde{e}_{\mu}{}^{b}h^{a}{}_{b} \, ,
\end{align}
where $h_{ab} \equiv e^{\mu}{}_{a}e^{\nu}{}_{b}h_{\mu\nu}$. Then, with the zero-torsion equation (expressed here in terms of differential forms): $\mathrm{d}e^a + \omega^a{}_b\wedge e^b = 0$, we find
\besubeqs
\begin{align}
    \omega_{\mu}{}_{AA} = \tfrac{\kappa}{2}\tilde{e}_{\mu}^{AA'}h_{A(3),A'} \, , \qquad &\text{ where } \quad h_{A(3),A'} := \partial{}_{A}{}^{A'}h_{AA,A'A'} \, , \\
    \omega_{\mu}{}_{A'A'} = -\tfrac{\kappa}{2}\tilde{e}_{\mu}^{AA'}h_{A,A'(3)} \, , \qquad &\text{ where } \quad h_{A,A'(3)} := -\partial{}^{A}{}_{A'}h_{AA,A'A'} \, ,
\end{align}
\esubeqs
where $h_{AB,A'B'} \equiv -\tfrac{1}{2}\sigma_{AA'}^{a}\sigma_{BB'}^b h_{ab}$. Note that the graviton field $h_{\mu\nu}$ is taken on-shell in the transverse-traceless gauge.

Now, we can write the Lagrangian \eqref{eq:L_GR_minimal_full} up to the first order in the graviton field $h_{\mu\nu}$. We find
\begin{align}
    \mathcal{L} = \tfrac{1}{2}\Phi^{A(2s)}\big(\square-m^2\big)\Phi_{A(2s)} + \mathcal{L}^{(0)}_{\text{int}} \, ,
\end{align}
where $\square := \partial_{\mu}\partial^{\mu}$, and
\begin{align}
    \mathcal{L}^{(0)}_{\text{int}} := \tfrac{\kappa}{2}\Big(2s\ h^{A}{}_{BC,C'}\Phi^{BA(2s-1)}\partial^{CC'}\Phi_{A(2s)} + \partial_{\mu}\Phi^{A(2s)}\partial_{\nu}\Phi_{A(2s)}h^{\mu\nu}\Big) \, ,
    \label{eq:L_int_GR_minimal}
\end{align}
because $\sqrt{-g} = 1 + \mathcal{O}(h^2)$ in our gauge choice. The corresponding three-point amplitudes are
\besubeqs
\label{eq:ampl_GR_minimal}
\begin{align}
    \mathcal{A}^{(0)}(1_{\alpha(2s)}, 2^{\beta(2s)}, 3^-) &= \tfrac{i\kappa}{m^{2s}}\Big((p_1\cdot\varepsilon^-)^2\lra{1_{\alpha}2^{\beta}}^{2s} - i\ 2s\ p_1\cdot\varepsilon^-\lra{1_{\alpha}3}\lra{2^{\beta}3}\lra{1_{\alpha}2^{\beta}}^{2s-1}\Big) \, , \\
    \mathcal{A}^{(0)}(1_{\alpha(2s)}, 2^{\beta(2s)}, 3^+) &= \tfrac{i\kappa}{m^{2s}}(p_1\cdot\varepsilon^+)^2\lra{1_{\alpha}2^{\beta}}^{2s} \, ,
\end{align}
\esubeqs
where the asymmetry comes from the fact that $h_{A(3),A'}$ propagates only the helicity ``$-$''. We easily check that $\mathcal{A}^{(0)}(1_{\alpha(2s)}, 2^{\beta(2s)}, 3^-) \neq \mathcal{A}^{(0)}(1_{\alpha(2s)}, 2^{\beta(2s)}, 3^+)_{\substack{\ra{\ } \leftrightarrow \ls{\ } \\ + \leftrightarrow -}}$, showing that the theory with minimal interactions is not parity-invariant.\footnote{In the particular cases $s=0$ and $s=\tfrac{1}{2}$, the minimal interaction is parity-invariant, and does not need non-minimal corrections.} It is useful for later to calculate
\begin{align}
    &\mathcal{A}^{(0)}(1_{\alpha(2s)}, 2^{\beta(2s)}, 3^-) - \mathcal{A}^{(0)}(1_{\alpha(2s)}, 2^{\beta(2s)}, 3^+)_{\substack{\ra{\ } \leftrightarrow \ls{\ } \\ + \leftrightarrow -}} \notag \\
    &\qquad = \tfrac{i\kappa}{m^{2s}}\Big((p_1\cdot\varepsilon^-)^2\big(\lra{1_{\alpha}2^{\beta}}^{2s} - \lrs{2^{\beta}1_{\alpha}}^{2s}\big) - i\ 2s\ p_1\cdot\varepsilon^-\lra{1_{\alpha}3}\lra{2^{\beta}3}\lra{1_{\alpha}2^{\beta}}^{2s-1}\Big) \notag \\
    &\qquad = \tfrac{i\kappa}{m^{2s}}(p_1\cdot\varepsilon^-)^2\Big(\lra{1_{\alpha}2^{\beta}}^{2s} - \lrs{2^{\beta}1_{\alpha}}^{2s} - 2s\ \big(\lra{1_{\alpha}2^{\beta}} - \lrs{2^{\beta}1_{\alpha}}\big)\lra{1_{\alpha}2^{\beta}}^{2s-1}\Big) \notag \\
    &\qquad = -\tfrac{i\kappa}{m^{2s}}(p_1\cdot\varepsilon^-)^2\big(\lra{1_{\alpha}2^{\beta}} - \lrs{2^{\beta}1_{\alpha}}\big)^2\sum_{k=0}^{2s-2}(2s-k-1)\lra{1_{\alpha}2^{\beta}}^{2s-k-2}\lrs{2^{\beta}1_{\alpha}}^k \notag \\
    &\qquad = \tfrac{i\kappa}{m^{2s}}\lra{1_{\alpha}3}^2\lra{2^{\beta}3}^2\sum_{k=0}^{2s-2}(2s-k-1)\lra{1_{\alpha}2^{\beta}}^{2s-k-2}\lrs{2^{\beta}1_{\alpha}}^k \, ,
    \label{eq:GR_A--A+}
\end{align}
where we used \eqref{eq:property_amplitudes} for the second and fourth equalities, and the third equality is obtained due to the following algebraic identity
\begin{align}
    a^n-b^n - n(a-b)a^{n-1} = -(a-b)^2\sum_{k=0}^{n-2}(n-k-1)a^{n-k-2}b^k \, ,
    \label{eq:algebraic_property_2}
\end{align}
which is obtained by dividing \eqref{eq:algebraic_property_1} by $(a-b)$, then taking its derivative with respect to $a$, and then multiplying by $-(a-b)^2$.


\subsection{First order non-minimal interaction}

Here we construct the most general first order non-minimal interaction term for a massive spin $s$ field interacting with gravity. For the interaction to be gauge invariant, it is convenient to write it in terms of gauge invariant objects, that is, the linearized Riemann tensor: $R_{\mu\nu\rho\sigma}$. In $sl(2,\mathbb{C})$ index language, due to its symmetry, the Riemann tensor can be decomposed into the following four spin-tensors
\besubeqs
\begin{align}
    &\bullet \text{ Related to the Ricci scalar: } & \quad &R \, , \\
    &\bullet \text{ Related to the traceless Ricci tensor: } & \quad &R_{AA,A'A'} \, , \\
    &\bullet \text{ The self-dual part of the Weyl tensor: } & \quad &C_{AAAA} \, , \\
    &\bullet \text{ The anti-self-dual part of the Weyl tensor: } & \quad &C_{A'A'A'A'} \, .
\end{align}
\esubeqs
The vacuum on-shell Einstein equations translate here as
\begin{align}
    R = 0 \qquad \text{ and } \qquad R_{AA,A'A'} = 0 \, ,
\end{align}
and the Bianchi identity on the Riemann tensor becomes
\begin{align}
    \nabla^{A}{}_{A'}C_{AAAA} \equiv 0 \qquad \text{ and } \qquad \nabla_{\!A}{}^{A'}C_{A'A'A'A'} \equiv 0 \, .
\end{align}
Therefore, the gravitational field in the first order non-minimal interaction terms is expressed by $C_{AAAA}$ and $C_{A'A'A'A'}$ (resp. briefly named as $C^-$ and $C^+$). As explained above, the part $C^-$ has only polarization $\varepsilon^-$ and $C^+$ only $\varepsilon^+$, where
\begin{align}
    \varepsilon^-_{AAAA}(p_3) = \ra{3}_{\!A}\ra{3}_{\!A}\ra{3}_{\!A}\ra{3}_{\!A} \qquad \text{ and } \qquad \varepsilon^+_{A'A'A'A'}(p_3) = \rs{3}_{A'}\rs{3}_{A'}\rs{3}_{A'}\rs{3}_{A'} \, ,
\end{align}
because they are related to the graviton field $h_{AA,A'A'}$ by
\begin{align}
    C_{A(4)} = \partial {}_A{}^{A'}\partial {}_A{}^{A'}h_{AA,A'A'} \qquad \text{ and } \qquad C_{A'(4)} = \partial {}^A{}_{A'}\partial {}^A{}_{A'}h_{AA,A'A'} \, .
\end{align}
Let us construct the ansatz now.

\subsubsection{Self-dual part of the interaction}

Because of the Bianchi identity, which has the same structure as the Yang-Mills equations of motion, the arguments that have been used to construct the ansatz in the Yang-Mills case remain true here, and we have the $C^-$-interaction ansatz
\begin{align}
    \mathcal{L}_{\text{int}}^{(1)-} = \sum_{k=0}^{2s-2}\alpha_{k}\big(\tfrac{2}{m^2}\big)^k\nabla_{\!A(k),A'(k)}\Phi^{A(k+2)C(2s-k-2)}C{}_{AA}{}^{BB}\nabla^{B(k),A'(k)}\Phi_{B(k+2),C(2s-k-2)} \, .
    \label{eq:L_GR_first-}
\end{align}
The corresponding three-point amplitude is
\begin{align}
    \mathcal{A}^{(1)-}(1_{\alpha(2s)}, 2^{\beta(2s)}, 3^-) = \tfrac{2i}{m^{2s}}\lra{1_{\alpha}3}^2\lra{2^{\beta}3}^2\sum_{k=0}^{2s-2}\alpha_{k}(-1)^k\lra{1_{\alpha}2^{\beta}}^{2s-k-2}\lrs{2^{\beta}1_{\alpha}}^{k} \, .
    \label{eq:ampl_GR_first-}
\end{align}

\subsubsection{Anti-self-dual part of the interaction}

The general ansatz for the interaction terms with $C^+$ has the same form as the one for $F^+$, that is,
\begin{align}
    \mathcal{L}_{\text{int}}^{(1)+} = \sum_{\ell=0}^{2s-2}\beta_{\ell}\big(\tfrac{2}{m^2}\big)^{\ell+2}\nabla^{A(\ell+2),A'(\ell+2)}\Phi_{A(\ell+2)C(2s-\ell-2)}C{}_{A'A'}{}^{B'B'}\nabla_{\!B(\ell+2),B'B'A'(\ell)}\Phi^{B(\ell+2)C(2s-\ell-2)} \, .
    \label{eq:L_GR_first+}
\end{align}
The associated amplitude related to the three-point diagram is, then
\begin{align}
    \mathcal{A}^{(1)+}(1_{\alpha(2s)}, 2^{\beta(2s)}, 3^+) = \tfrac{2i}{m^{2s}}\lrs{3\ 1_{\alpha}}^2\lrs{3\ 2^{\beta}}^2\sum_{\ell=0}^{2s-2}\beta_{\ell}(-1)^{\ell}\lrs{1_{\alpha}2^{\beta}}^{\ell}\lra{2^{\beta}1_{\alpha}}^{2s-\ell-2} \, .
    \label{eq:ampl_GR_first+}
\end{align}

\subsubsection{Parity}

Now, we check if we can obtain a parity-invariant theory for a massive field interacting with a graviton field, at first order in this graviton field, and what constraints it implies on the structure of the interactions. The Lagrangian of this theory is
\begin{align}
    \mathcal{L} = \tfrac{1}{2}\Phi^{A(2s)}\big(\square-m^2\big)\Phi_{A(2s)} + \mathcal{L}^{(0)}_{\text{int}} + \mathcal{L}^{(1)-}_{\text{int}} + \mathcal{L}^{(1)+}_{\text{int}} \, ,
\end{align}
where $\mathcal{L}^{(0)}_{\text{int}}$, $\mathcal{L}^{(1)-}_{\text{int}}$ and $\mathcal{L}^{(1)+}_{\text{int}}$ are defined respectively in \eqref{eq:L_int_GR_minimal}, \eqref{eq:L_GR_first-} and \eqref{eq:L_GR_first+}. The corresponding three-point amplitudes are then
\besubeqs
\begin{align}
    \mathcal{A}(1_{\alpha(2s)}, 2^{\beta(2s)}, 3^-) &= \mathcal{A}^{(0)}(1_{\alpha(2s)}, 2^{\beta(2s)}, 3^-) + \mathcal{A}^{(1)-}(1_{\alpha(2s)}, 2^{\beta(2s)}, 3^-) \, , \\
    \mathcal{A}(1_{\alpha(2s)}, 2^{\beta(2s)}, 3^+) &= \mathcal{A}^{(0)}(1_{\alpha(2s)}, 2^{\beta(2s)}, 3^+) + \mathcal{A}^{(1)+}(1_{\alpha(2s)}, 2^{\beta(2s)}, 3^+) \, ,
\end{align}
\esubeqs
where we have to use \eqref{eq:ampl_GR_minimal}, \eqref{eq:ampl_GR_first-} and \eqref{eq:ampl_GR_first+}. Requiring parity invariance, we have to impose
\begin{align}
    &\mathcal{A}(1_{\alpha(2s)}, 2^{\beta(2s)}, 3^-) = \mathcal{A}(1_{\alpha(2s)}, 2^{\beta(2s)}, 3^+)_{\substack{\ra{\ } \leftrightarrow \ls{\ } \\ + \leftrightarrow -}} \notag \\
    \Leftrightarrow \quad & \kappa\sum_{k=0}^{2s-2}(2s-k-1)\lra{1_{\alpha}2^{\beta}}^{2s-k-2}\lrs{2^{\beta}1_{\alpha}}^k + 2\sum_{k=0}^{2s-2}\alpha_{k}(-1)^k\lra{1_{\alpha}2^{\beta}}^{2s-k-2}\lrs{2^{\beta}1_{\alpha}}^{k} \notag \\
    &\hspace{6.6cm} - 2\sum_{\ell=0}^{2s-2}\beta_{\ell}(-1)^{\ell}\lra{2^{\beta}1_{\alpha}}^{\ell}\lrs{1_{\alpha}2^{\beta}}^{2s-\ell-2} = 0 \notag \\
    \Leftrightarrow \quad & \sum_{k=0}^{2s-2}\big((-1)^k(2s-k-1)\tfrac{\kappa}{2}+\alpha_k-\beta_{2s-k-2}\big)\lra{1_{\alpha}2^{\beta}}^{2s-k-2}\lrs{1_{\alpha}2^{\beta}}^k = 0 \notag \\
    \Leftrightarrow \quad & \boxed{\alpha_k = -\tfrac{(-1)^k}{2}(2s-k-1)\kappa+\beta_{2s-k-2}} \, , \quad \forall k \in \bbl 0, 2s-2 \bbr \, ,
    \label{eq:result_coeff_GR}
\end{align}
where we used \eqref{eq:GR_A--A+} for the second equality. By fixing all $\beta$'s to zero, we recover the result of \cite{Cangemi:2023bpe}. Here we found all the cubic interactions for a massive spin-$s$ field interacting with a graviton that are parity-invariant.


\newpage
\subsection{First order interaction for two different masses}

As in the Yang-Mills case, there is no minimal interaction between two different fields. Therefore, the first order interactions we can construct are non-minimal. The general ansatz is constructed similarly, and we find
\besubeqs
\label{eq:L_GR_diff_mass_first}
\begin{align}
    \mathcal{L}_{m_{1,2}}^{(1)-} &= \sum_{k=0}^{2s-2}\gamma_{k}\big(\tfrac{2}{m_1m_2}\big)^k\nabla_{\!A(k),A'(k)}\Phi^{A(k+2)C(2s-k-2)}C{}_{AA}{}^{BB}\nabla^{B(k),A'(k)}\Psi_{B(k+2),C(2s-k-2)} \, , 
    \label{eq:L_GR_diff_mass_first-} \\
    \mathcal{L}_{m_{1,2}}^{(1)+} &= \sum_{\ell=0}^{2s-2}\zeta_{\ell}\big(\tfrac{2}{m_1m_2}\big)^{\ell+2}\nabla^{A(\ell+2),A'(\ell+2)}\Phi_{A(\ell+2)C(2s-\ell-2)}C{}_{A'A'}{}^{B'B'}\nabla_{\!B(\ell+2),B'B'A'(\ell)}\Psi^{B(\ell+2)C(2s-\ell-2)} \, ,
    \label{eq:L_GR_diff_mass_first+}
\end{align}
\esubeqs
where $\Phi$ and $\Psi$ are, respectively, of mass $m_1$ and $m_2$. The corresponding three-point amplitudes are
\besubeqs
\begin{align}
    \mathcal{A}^{m_{1,2}}(1_{\alpha(2s)}, 2^{\beta(2s)}, 3^-) &= \tfrac{i}{m_1^{s}m_2^{s}}\lra{1_{\alpha}3}^2\lra{2^{\beta}3}^2\sum_{k=0}^{2s-2}\gamma_{k}\lra{1_{\alpha}2^{\beta}}^{2s-k-2}\lrs{1_{\alpha}2^{\beta}}^{k} \, ,
    \label{eq:ampl_GR_diff_mass_first-} \\
    \mathcal{A}^{m_{1,2}}(1_{\alpha(2s)}, 2^{\beta(2s)}, 3^+) &= \tfrac{i}{m_1^{s}m_2^{s}}\lrs{3\ 1_{\alpha}}^2\lrs{3\ 2^{\beta}}^2\sum_{\ell=0}^{2s-2}\zeta_{\ell}\lrs{2^{\beta}1_{\alpha}}^{\ell}\lra{2^{\beta}1_{\alpha}}^{2s-\ell-2} \, .
    \label{eq:ampl_GR_diff_mass_first+}
\end{align}
\esubeqs

\subsubsection{Parity}

For this interaction to be parity-invariant, we need to impose
\begin{align}
    &\mathcal{A}^{m_{1,2}}(1_{\alpha(2s)}, 2^{\beta(2s)}, 3^-) = \mathcal{A}^{m_{1,2}}(1_{\alpha(2s)}, 2^{\beta(2s)}, 3^+)_{\substack{\ra{\ } \leftrightarrow \ls{\ } \\ + \leftrightarrow -}} \notag \\
    \Leftrightarrow \quad &\lra{1_{\alpha}3}^2\lra{2^{\beta}3}^2\sum_{k=0}^{2s-2}\gamma_{k}\lra{1_{\alpha}2^{\beta}}^{2s-k-2}\lrs{1_{\alpha}2^{\beta}}^{k} = \lra{1_{\alpha}3}^2\lra{2^{\beta}3}^2\sum_{\ell=0}^{2s-2}\zeta_{\ell}\lra{1_{\alpha}2^{\beta}}^{\ell}\lrs{1_{\alpha}2^{\beta}}^{2s-\ell-2} \notag \\
    \Leftrightarrow \quad &\sum_{k=0}^{2s-2}(\gamma_{k} - \zeta_{2s-k-2})\lra{1_{\alpha}2^{\beta}}^{2s-k-2}\lrs{1_{\alpha}2^{\beta}}^{k} = 0 \notag \\
    \Leftrightarrow \quad &\boxed{\gamma_{k} = \zeta_{2s-k-2}} \, , \quad \forall k\in \bbl 0, 2s-2 \bbr \, .
    \label{eq:result_coeff_GR_masses}
\end{align}
Here we found all parity-invariant cubic interactions for two different massive particles of same spin with a graviton field.


\subsection{First order interaction for two different spins}

Again, as in the Yang-Mills case, it is more convenient (but equivalent) to contract the indices of $C$ with the indices of the field with the highest spin. The ansatz for the first order interacting terms then becomes
\besubeqs
\label{eq:L_GR_diff_spin_first}
\begin{align}
    \mathcal{L}_{s_{1,2}}^{(1)-} &= \tfrac{1}{m_2^{\tilde{s}-2}}\sum_{k=\tilde{s}-2}^{s_1 + s_2 -2}\eta_{k}\big(\tfrac{\sqrt{2}}{m_1}\big)^{k}\big(\tfrac{\sqrt{2}}{m_2}\big)^{k+2-\tilde{s}}\nabla_{\!A(k),A'(k)}\Phi^{A(2s_1)}C{}_{A(4)} \notag \\[-2mm]
    &\hspace{5.5cm} \nabla^{B(k+2-\tilde{s})}{}_{A(\tilde{s}-2),}{}^{A'(k)}\Psi_{B(k+2-\tilde{s})A(s_1+s_2-k-2)} \, , 
    \label{eq:L_GR_diff_spin_first-} \\
    \mathcal{L}_{s_{1,2}}^{(1)+} &= \tfrac{1}{m_2^{\tilde{s}-2}}\sum_{\ell=\tilde{s}-2}^{s_1 + s_2 - 2}\lambda_{\ell}\big(\tfrac{\sqrt{2}}{m_1}\big)^{\ell+4}\big(\tfrac{\sqrt{2}}{m_2}\big)^{\ell+2-\tilde{s}}\nabla^{A(\ell+4),A'(\ell+4)}\Phi_{A(2s_1)}C{}_{A'(4)} \notag \\[-2mm]
    &\hspace{5.5cm} \nabla_{\!B(\ell+2-\tilde{s})}{}^{A(\tilde{s}-2)}{}_{,A'(\ell)}\Psi^{B(\ell+2-\tilde{s})A(s_1+s_2-\ell-2)} ,
    \label{eq:L_GR_diff_spin_first+}
\end{align}
\esubeqs
where $s_1 \geq s_2 + 2$. The three-point amplitudes are then
\besubeqs
\begin{align}
    \mathcal{A}^{-} &= \tfrac{i}{m_1^{s_1}m_2^{s_1-2}}\lra{1_{\alpha}3}^4\lra{1_{\alpha}2^{\gamma}}^{\tilde{s}-2}\lrs{1_{\alpha}2_{\gamma}}^{\tilde{s}-2}\sum_{k=\tilde{s}-2}^{s_1 + s_2 - 2}\eta_{k}\lra{1_{\alpha}2^{\beta}}^{s_1+s_2-k-2}\lrs{1_{\alpha}2^{\beta}}^{k+2-\tilde{s}} \, , 
    \label{eq:ampl_GR_diff_spin_first-} \\
    \mathcal{A}^{+} &= \tfrac{i}{m_1^{s_1}m_2^{s_1-2}}\lrs{3\ 1_{\alpha}}^4\lra{2_{\gamma}1_{\alpha}}^{\tilde{s}-2}\lrs{2^{\gamma}1_{\alpha}}^{\tilde{s}-2}\sum_{\ell=\tilde{s}-2}^{s_1 + s_2 - 2}\lambda_{\ell}\lra{2^{\beta}1_{\alpha}}^{s_1+s_2-\ell-2}\lrs{2^{\beta}1_{\alpha}}^{\ell+2-\tilde{s}} \, ,
    \label{eq:ampl_GR_diff_spin_first+}
\end{align}
\esubeqs
where $\mathcal{A}^{-} := \mathcal{A}^{s_{1,2}}(1_{\alpha(2s_1)}, 2^{\beta(2s_2)}, 3^-)$ and $\mathcal{A}^{+} := \mathcal{A}^{s_{1,2}}(1_{\alpha(2s_1)}, 2^{\beta(2s_2)}, 3^+)$.

\subsubsection{Parity}

For this interaction to be parity-invariant, we need to impose
\begin{align}
    &\mathcal{A}^{s_{1,2}}(1_{\alpha(2s_1)}, 2^{\beta(2s_2)}, 3^-) = \mathcal{A}^{s_{1,2}}(1_{\alpha(2s_1)}, 2^{\beta(2s_2)}, 3^+)_{\substack{\ra{\ } \leftrightarrow \ls{\ } \\ + \leftrightarrow -}} \notag \\
    \Leftrightarrow \quad &\sum_{k=\tilde{s}-2}^{s_1 + s_2 - 2}\eta_{k}\lra{1_{\alpha}2^{\beta}}^{s_1+s_2-k-2}\lrs{1_{\alpha}2^{\beta}}^{k+2-\tilde{s}} = (-1)^{\tilde{s}-2}\sum_{\ell=\tilde{s}-2}^{s_1 + s_2 - 2}\lambda_{\ell}\lra{1_{\alpha}2^{\beta}}^{\ell+2-\tilde{s}}\lrs{1_{\alpha}2^{\beta}}^{s_1+s_2-\ell-2} \notag \\
    \Leftrightarrow \quad &\sum_{k=\tilde{s}-2}^{s_1 + s_2 - 2}\eta_{k}\lra{1_{\alpha}2^{\beta}}^{s_1+s_2-k-2}\lrs{1_{\alpha}2^{\beta}}^{k+2-\tilde{s}} = (-1)^{\tilde{s}-2}\sum_{k=\tilde{s}-2}^{s_1+s_2-2}\lambda_{2s_1-k-4}\lra{1_{\alpha}2^{\beta}}^{s_1+s_2-k-2}\lrs{1_{\alpha}2^{\beta}}^{k+2-\tilde{s}} \notag \\
    \Leftrightarrow \quad 
    &\boxed{\eta_{k} = (-1)^{\tilde{s}-2}\lambda_{2s_1-k-4}} \, , \quad \forall k\in \bbl s_1-s_2-2, s_1+s_2-2 \bbr \, ,
    \label{eq:result_coeff_GR_spins}
\end{align}
where we used \eqref{eq:parity_on_little_group_indices}. We found equivalent results for Yang-Mills and gravity. However, for gravity, we still have one case to consider: two different spins but with $s_1 = s_2 + 1$. Indeed, it is not included in the previous ansatz, but can be considered with the following one\footnote{Note that this interaction excludes the case $s_1=1$, $s_2=0$. Indeed, a non-minimal cubic interaction is not possible in this case. The only consistent scalar we can build is $\nabla^A{}_{A'}\Phi^{AA}C_{AAAA}\nabla^{AA'}\Psi$, that is equal, up to a total derivative, to $-\Phi^{AA}C_{AAAA}\nabla^A{}_{A'}\nabla^{AA'}\Psi$, which is zero at cubic order.}
\besubeqs
\label{eq:L_GR_diff1_spin_first}
\begin{align}
    \mathcal{L'}_{s_{1,2}}^{(1)-} &= \sum_{k=0}^{2s_1-3}\!\!\eta'_{k}\big(\tfrac{2}{m_1m_2}\big)^k\nabla_{\!A(k),A'(k)}\Phi^{A(2s_1)}C{}_{A(3)}{}^{B}\nabla^{B(k),A'(k)}\Psi_{B(k+1)A(2s_1-k-3)} \, , 
    \label{eq:L_GR_diff1_spin_first-} \\
    \mathcal{L'}_{s_{1,2}}^{(1)+} &= \sum_{\ell=0}^{2s_1-3}\!\!\lambda'_{\ell}\big(\tfrac{2}{m_1m_2}\big)^{\ell+1}\big(\tfrac{\sqrt{2}}{m_1}\big)^2\nabla^{A(\ell+3),A'(\ell+3)}\Phi_{A(2s_1)}C{}_{A'(3)}{}^{B'}\nabla_{\!B(\ell+1),B'A'(\ell)}\Psi^{B(\ell+1)A(2s_1-\ell-3)} \, ,
    \label{eq:L_GR_diff1_spin_first+}
\end{align}
\esubeqs
for which the three-point amplitudes are
\besubeqs
\begin{align}
    \mathcal{A}'^{s_{1,2}}(1_{\alpha(2s_1)}, 2^{\beta(2s_2)}, 3^-) &= \tfrac{-i}{m_1^{s_1}m_2^{s_1-1}}\lra{1_{\alpha}3}^3\lra{2^{\beta}3}\sum_{k=0}^{2s_1-3}\eta'_{k}\lra{1_{\alpha}2^{\beta}}^{2s_1-k-3}\lrs{1_{\alpha}2^{\beta}}^{k} \, , 
    \label{eq:ampl_GR_diff1_spin_first-} \\
    \mathcal{A}'^{s_{1,2}}(1_{\alpha(2s_1)}, 2^{\beta(2s_2)}, 3^+) &= \tfrac{i}{m_1^{s_1}m_2^{s_1-1}}\lrs{3\ 1_{\alpha}}^3\lrs{3\ 2^{\beta}}\sum_{\ell=0}^{2s_1-3}\lambda'_{\ell}\lra{2^{\beta}1_{\alpha}}^{2s_1-\ell-3}\lrs{2^{\beta}1_{\alpha}}^{\ell} \, ,
    \label{eq:ampl_GR_diff1_spin_first+}
\end{align}
\esubeqs
with which imposing parity-invariance leads to
\begin{align}
    &\mathcal{A}'^{s_{1,2}}(1_{\alpha(2s_1)}, 2^{\beta(2s_2)}, 3^-) = \mathcal{A}'^{s_{1,2}}(1_{\alpha(2s_1)}, 2^{\beta(2s_2)}, 3^+)_{\substack{\ra{\ } \leftrightarrow \ls{\ } \\ + \leftrightarrow -}} \notag \\
    \Leftrightarrow \quad &\sum_{k=0}^{2s_1-3}\eta'_{k}\lra{1_{\alpha}2^{\beta}}^{2s_1-k-3}\lrs{1_{\alpha}2^{\beta}}^{k} = -\sum_{\ell=0}^{2s_1-3}\lambda'_{\ell}\lrs{1_{\alpha}2^{\beta}}^{2s_1-\ell-3}\lra{1_{\alpha}2^{\beta}}^{\ell} \notag \\
    \Leftrightarrow \quad &\boxed{\eta'_{k} = -\lambda'_{2s_1-k-3}} \, , \quad \forall k\in \bbl 0, 2s_1-3 \bbr \, .
    \label{eq:result_coeff_GR_spins(1)}
\end{align}
Here we found all parity-invariant cubic interactions for two different massive particles of different spins with a graviton field.


\section{More on parity}
\label{sec:Parity}

We now explain the origin of the parity constraints in the form of interactions. To do so, the idea is to rewrite the interaction terms in the most optimal way, by invoking all approaches for massive fields (see \cite{Delplanque:2024bmn}), defined in \eqref{eq:change_approach_massive}, to use a more convenient field frame where the number of derivatives is minimal. For massless fields, we use the redefinitions \eqref{eq:change_approach_massless}. Considering these redefinitions and the following assumptions
\besubeqs
\begin{align}
    \mathcal{P}\Phi_{A(s),A'(s)} &= \Phi^{A(s),A'(s)} \, , \\
    \mathcal{P}\Phi_{A(s+\tfrac{1}{2}),A'(s-\tfrac{1}{2})} &= \Phi^{A(s-\tfrac{1}{2}),A'(s+\tfrac{1}{2})} \, ,
\end{align}
\esubeqs
we deduce straightforwardly
\begin{align}
    \mathcal{P}\Phi_{A(k),A'(\ell)} = \Phi^{A(\ell),A'(k)} \, .
    \label{eq:parity_binome}
\end{align}
The relation \eqref{eq:parity_binome} holds for both massive and massless fields here and allows us to construct pairs of fields exchanged by parity.

\noindent N.B.: In this work, we considered parity only through its action on tensor structures, but fields can have an intrinsic parity in addition to the parity of their tensor structure. Considering intrinsic parity transformations would give factors $\pm 1$ to fields, giving these factors to amplitudes, which would change the relations between coefficients of the interaction terms for the parity of the theory to be preserved. Nevertheless, such modifications would not change the structure of the results and the idea of this work, that is, having a control on parity. Therefore, we do not explicitly consider intrinsic parity here.


\subsection{Yang-Mills interaction}

Let us begin with the case of two identical massive fields interacting with a Yang-Mills field. Using the redefinition of fields \eqref{eq:change_approach_massive}, we can rewrite the non-minimal interaction part \eqref{eq:L_YM_first-} and \eqref{eq:L_YM_first+}, with parity imposed (i.e. using \eqref{eq:result_coef_YM}) as
\begin{align}
    \mathcal{L}_{\text{int}}^{(1)-} + \mathcal{L}_{\text{int}}^{(1)+} = \sum_{k=0}^{2s-1}\alpha_k\Phi^{A(2s-k),A'(k)}&F{}_A{}^B\Phi_{BA(2s-k-1),A'(k)} \notag \\
    + \sum_{k=0}^{2s-1}\big(\alpha_k +& (-1)^kg\big)\Phi_{A(k),A'(2s-k)}F{}^{A'}{}_{B'}\Phi^{A(k),B'A'(2s-k-1)} \, .
    \label{eq:parity_YM_L(1)}
\end{align}
The minimal-interaction term \eqref{eq:L_YM_minimal} can be rewritten as
\begin{align}
    \mathcal{L}^{(0)}_{\text{int}} = \mathcal{L}^{(0)}_{\text{P}} + \mathcal{L}^{(0)}_{\text{NP}} \, ,
\end{align}
where
\besubeqs
\begin{align}
    \mathcal{L}^{(0)}_{\text{P}} :=& \tfrac{g}{2}\Big(\Phi_i^{A(2s)}t_a^{ij}A^a_{\mu}\partial^{\mu}\Phi_{j}{}_{A(2s)} + \Phi_i{}_{A'(2s)}t_a^{ij}A^a_{\mu}\partial^{\mu}\Phi_{j}{}^{A'(2s)}\Big) \, , \\
    \mathcal{L}^{(0)}_{\text{NP}} :=& \tfrac{g}{2}\Big(\Phi_i^{A(2s)}t_a^{ij}A^a_{\mu}\partial^{\mu}\Phi_{j}{}_{A(2s)} - \Phi_i{}_{A'(2s)}t_a^{ij}A^a_{\mu}\partial^{\mu}\Phi_{j}{}^{A'(2s)}\Big) \, .
\end{align}
\esubeqs
Earlier, we showed that the minimal interaction is not parity-invariant. Here, we split it into its parity-invariant and non-parity-invariant parts $\mathcal{L}^{(0)}_{\text{P}}$ and $\mathcal{L}^{(0)}_{\text{NP}}$. The three-point amplitudes associated with $\mathcal{L}^{(0)}_{\text{NP}}$ are
\besubeqs
\begin{align}
    \mathcal{A}^- &= \tfrac{gt^a_{ij}}{m^{2s}}\Big(\lra{1_{\alpha}2^{\beta}}^{2s} - \lrs{2^{\beta}1_{\alpha}}^{2s}\Big)p_1\cdot\varepsilon_3^{-} = \tfrac{igt^a_{ij}}{m^{2s}}\lra{1_{\alpha}3}\lra{2^{\beta}3}\sum_{k=0}^{2s-1}\lra{1_{\alpha}2^{\beta}}^{2s-k-1}\lrs{2^{\beta}1_{\alpha}}^{k} \, , \\
    \mathcal{A}^+ &= \tfrac{gt^a_{ij}}{m^{2s}}\Big(\lra{1_{\alpha}2^{\beta}}^{2s} - \lrs{2^{\beta}1_{\alpha}}^{2s}\Big)p_1\cdot\varepsilon_3^{+} = \tfrac{-igt^a_{ij}}{m^{2s}}\lrs{3\ 1_{\alpha}}\lrs{3\ 2^{\beta}}\sum_{k=0}^{2s-1}\lra{1_{\alpha}2^{\beta}}^{k}\lrs{2^{\beta}1_{\alpha}}^{2s-k-1} \, ,
\end{align}
\esubeqs
where we used \eqref{eq:algebraic_property_1}, \eqref{eq:property_amplitudes} and \eqref{eq:property_amplitudes+_app}. These three-point amplitudes are obtained from the following interaction terms
\besubeqs
\begin{align}
    &\tfrac{1}{2}\sum_{k=0}^{2s-1}(-1)^kg\Phi^{A(2s-k),A'(k)}F{}_A{}^B\Phi_{BA(2s-k-1),A'(k)} \, , \\
    - &\tfrac{1}{2}\sum_{k=0}^{2s-1}(-1)^kg\Phi_{A(k),A'(2s-k)}F{}^{A'}{}_{B'}\Phi^{A(k),B'A'(2s-k-1)} \, .
\end{align}
\esubeqs
Therefore, we can write (at least at this order and up to total derivatives)
\begin{align}
    \mathcal{L}^{(0)}_{\text{NP}} = \tfrac{1}{2}\!\sum_{k=0}^{2s-1}(-1)^kg\Big(\Phi^{A(2s-k),A'(k)}&F{}_A{}^B\Phi_{BA(2s-k-1),A'(k)} - \Phi_{A(k),A'(2s-k)}F{}^{A'}{}_{B'}\Phi^{A(k),B'A'(2s-k-1)}\Big) \, .
\end{align}
The total first order parity-invariant interaction for a massive spin-$s$ field with a Yang-Mills one is
\begin{align}
    \mathcal{L}_{\text{int}}^{(0)} + \mathcal{L}_{\text{int}}^{(1)-} + \mathcal{L}_{\text{int}}^{(1)+} = \mathcal{L}^{(0)}_{\text{P}} + \sum_{k=0}^{2s-1}\big(\alpha_k+\tfrac{(-1)^kg}{2}\big)&\Big(\Phi^{A(2s-k),A'(k)}F{}_A{}^B\Phi_{BA(2s-k-1),A'(k)} \notag \\
    &+ \Phi_{A(k),A'(2s-k)}F{}^{A'}{}_{B'}\Phi^{A(k),B'A'(2s-k-1)}\Big) \, ,
\end{align}
where we see that the parity-invariance is manifest: the interaction is expressed as a sum of an expression and its parity transform. Note that the non-minimal interaction cannot completely reproduce the minimal interaction amplitude. Besides, the minimal interaction automatically produces a non-zero amplitude for each helicity (but non-parity-invariant), and that is even for the total amplitude when a non-minimal interaction is present. Therefore, we understand that there is an untouchable ``nucleus'' in the minimal interaction that produces an amplitude for each helicity that cannot be obtained from a non-minimal interaction, and, miraculously, is parity-invariant; it is $\mathcal{L}^{(0)}_{\text{P}}$ here. One can therefore always cancel the non-parity-invariant part of the minimal interaction by adding a convenient non-minimal interaction, as has been done in \cite{Cangemi:2023bpe} and generalized here.

Let us consider the interactions between different chiral fields now. In these cases, the development is more direct. The full parity-invariant first order non-minimal interaction for two fields of different masses reads
\begin{align}
    \mathcal{L}_{m_{1,2}}^{(1)-} &+ \mathcal{L}_{m_{1,2}}^{(1)+} = \\
    &\sum_{k=0}^{2s-1}\gamma_k\Big(\Phi^{A(2s-k),A'(k)}F{}_A{}^B\Psi_{BA(2s-k-1),A'(k)} + \Phi_{A(k),A'(2s-k)}F{}^{A'}{}_{B'}\Psi^{A(k),B'A'(2s-k-1)}\Big) , \notag
\end{align}
where the left-hand side is defined in \eqref{eq:L_YM_diff_mass_first}, and we used \eqref{eq:result_coeff_YM_masses}. The parity is then manifest. Now, the full parity-invariant first order non-minimal interaction for two fields of different spins reads
\begin{align}
    \mathcal{L}_{s_{1,2}}^{(1)-} + \mathcal{L}_{s_{1,2}}^{(1)+} = \big(\tfrac{-1}{m_2}\big)^{\tilde{s}-1}&\sum_{k=\tilde{s}-1}^{s_1+s_2-1}\eta_k\Big(\Phi^{A(2s_1-k),A'(k)}F_{AA}D_{A(\tilde{s}-1),A'(\tilde{s}-1)}\Psi_{A(s_1+s_2-k-1),A'(k+1-\tilde{s})} \notag \\ 
    &+ \Phi_{A(k),A'(2s_1-k)}F^{A'A'}D^{A(\tilde{s}-1),A'(\tilde{s}-1)}\Psi^{A(k+1-\tilde{s}),A'(s_1+s_2-k-1)}\Big) ,
\end{align}
where the left-hand side is defined in \eqref{eq:L_YM_diff_spin_first}, and we used \eqref{eq:result_coeff_YM_spins}. The parity is then manifest.


\subsection{Gravitational interaction}

Let us apply the same procedure to the gravitational case. The minimal interaction \eqref{eq:L_GR_minimal_full} can be rewritten as
\begin{align}
    \mathcal{L}_{\text{int}}^{(0)} = \mathcal{L}_{\text{P}}^{(0)} + \mathcal{L}_{\text{NP}}^{(0)} \, ,
\end{align}
where
\besubeqs
\begin{align}
    \mathcal{L}_{\text{P}}^{(0)} &:= \tfrac{\kappa}{4}\Big(\big(2s\ h^{A}{}_{BC,C'}\Phi^{BA(2s-1)}\partial^{CC'}\Phi_{A(2s)} + \partial_{\mu}\Phi^{A(2s)}\partial_{\nu}\Phi_{A(2s)}h^{\mu\nu}\big) \notag \\
    &\qquad + \big(2s\ h^{C,C'B'}{}_{A'}\Phi_{B'A'(2s-1)}\partial_{CC'}\Phi^{A'(2s)} + \partial_{\mu}\Phi_{A'(2s)}\partial_{\nu}\Phi^{A'(2s)}h^{\mu\nu}\big)\Big) \, , \\
    \mathcal{L}_{\text{NP}}^{(0)} &:= \tfrac{\kappa}{4}\Big(\big(2s\ h^{A}{}_{BC,C'}\Phi^{BA(2s-1)}\partial^{CC'}\Phi_{A(2s)} + \partial_{\mu}\Phi^{A(2s)}\partial_{\nu}\Phi_{A(2s)}h^{\mu\nu}\big) \notag \\
    &\qquad - \big(2s\ h^{C,C'B'}{}_{A'}\Phi_{B'A'(2s-1)}\partial_{CC'}\Phi^{A'(2s)} + \partial_{\mu}\Phi_{A'(2s)}\partial_{\nu}\Phi^{A'(2s)}h^{\mu\nu}\big)\Big) \, .
\end{align}
\esubeqs
One can directly see that $\mathcal{L}_{\text{P}}^{(0)}$ is parity-invariant and $\mathcal{L}_{\text{NP}}^{(0)}$ is not. It is straightforward, by using \eqref{eq:algebraic_property_2}, \eqref{eq:property_amplitudes_app} and \eqref{eq:property_amplitudes+_app}, to show that the three-point amplitudes associated with $\mathcal{L}_{\text{NP}}^{(0)}$ are
\besubeqs
\begin{align}
    \mathcal{A}(1_{\alpha(2s)}, 2^{\beta(2s)}, 3^-) &= \tfrac{i\kappa}{2m^{2s}}\lra{1_{\alpha}3}^2\lra{2^{\beta}3}^2\sum_{k=0}^{2s-2}(2s-k-1)\lra{1_{\alpha}2^{\beta}}^{2s-k-2}\lrs{2^{\beta}1_{\alpha}}^k \, , \\
    \mathcal{A}(1_{\alpha(2s)}, 2^{\beta(2s)}, 3^+) &= \tfrac{-i\kappa}{2m^{2s}}\lrs{1_{\alpha}3}^2\lrs{2^{\beta}3}^2\sum_{\ell=0}^{2s-2}(2s-\ell-1)\lra{1_{\alpha}2^{\beta}}^{\ell}\lrs{2^{\beta}1_{\alpha}}^{2s-\ell-2} \, .
\end{align}
\esubeqs
These amplitudes are obtained by the following interaction terms
\besubeqs
\begin{align}
    \tfrac{\kappa}{4}&\sum_{k=0}^{2s-2}(-1)^k(2s-k-1)\Phi^{A(2s-k),A'(k)}C{}_{AA}{}^{BB}\Phi_{BBA(2s-k-2),A'(k)} \, , \\
    -\tfrac{\kappa}{4}&\sum_{k=0}^{2s-2}(-1)^{k}(2s-k-1)\Phi_{A(k),A'(2s-k)}C{}^{A'A'}{}_{B'B'}\Phi^{A(k),B'B'A'(2s-k-2)} \, .
\end{align}
\esubeqs
Therefore, we can write (at least at this order and up to total derivatives)
\begin{align}
     \mathcal{L}_{\text{NP}}^{(0)} = \tfrac{\kappa}{4}\sum_{k=0}^{2s-2}(-1)^k(2s-k-1)\Big(&\Phi^{A(2s-k),A'(k)}C{}_{AA}{}^{BB}\Phi_{BBA(2s-k-2),A'(k)} \notag \\
     &- \Phi_{A(k),A'(2s-k)}C{}^{A'A'}{}_{B'B'}\Phi^{A(k),B'B'A'(2s-k-2)}\Big) \, .
\end{align}
The total first order parity-invariant interaction for a massive spin-$s$ field with a graviton is
\begin{align}
    \mathcal{L}_{\text{int}}^{(0)} + \mathcal{L}_{\text{int}}^{(1)-} + \mathcal{L}_{\text{int}}^{(1)+} = \mathcal{L}^{(0)}_{\text{P}} + \sum_{k=0}^{2s-2}\big(\alpha_k &+ \tfrac{2s-k-1}{4}(-1)^k\kappa\big)\Big(\Phi^{A(2s-k),A'(k)}C{}_{AA}{}^{BB}\Phi_{BBA(2s-k-2),A'(k)} \notag \\
     &+ \Phi_{A(k),A'(2s-k)}C{}^{A'A'}{}_{B'B'}\Phi^{A(k),B'B'A'(2s-k-2)}\Big) \, ,
\end{align}
where we recall \eqref{eq:L_GR_first-}, \eqref{eq:L_GR_first+} and \eqref{eq:result_coeff_GR}. As in the Yang-Mills case, we see that the parity-invariance is manifest.

Let us consider the interactions with different chiral fields now. As for Yang-Mills, in these cases, the development is more direct. The full parity-invariant first order non-minimal interaction for two fields of different masses reads
\begin{align}
    \mathcal{L}_{m_{1,2}}^{(1)-} + \mathcal{L}_{m_{1,2}}^{(1)+} = \sum_{k=0}^{2s-2}\gamma_k\Big(&\Phi^{A(2s-k),A'(k)}C{}_{AA}{}^{BB}\Psi_{BBA(2s-k-2),A'(k)} \notag \\
    &+ \Phi_{A(k),A'(2s-k)}C{}^{A'A'}{}_{B'B'}\Psi^{A(k),B'B'A'(2s-k-2)}\Big) \, ,
\end{align}
where the left-hand side is defined in \eqref{eq:L_GR_diff_mass_first}, and we used \eqref{eq:result_coeff_GR_masses}. The parity is then manifest. Now, the full parity-invariant first order non-minimal interaction for two fields of different spins reads
\begin{align}
    \mathcal{L}_{s_{1,2}}^{(1)-} + \mathcal{L}_{s_{1,2}}^{(1)+} = \big(\tfrac{-1}{m_2}\big)^{\tilde{s}-2}&\sum_{k=\tilde{s}-2}^{s_1+s_2-2}\eta_k\Big(\Phi^{A(2s_1-k),A'(k)}C_{A(4)}\nabla_{\!A(\tilde{s}-2),A'(\tilde{s}-2)}\Psi_{A(s_1+s_2-k-2),A'(k+2-\tilde{s})} \notag \\ 
    &+ \Phi_{A(k),A'(2s_1-k)}C^{A'(4)}\nabla^{A(\tilde{s}-2),A'(\tilde{s}-2)}\Psi^{A(k+2-\tilde{s}),A'(s_1+s_2-k-2)}\Big) ,
\end{align}
where the left-hand side is defined in \eqref{eq:L_GR_diff_spin_first}, and we used \eqref{eq:result_coeff_GR_spins}. The parity is then manifest. Finally, let us look at the case where spins differ by one unit. The full parity-invariant interaction is
\begin{align}
    \mathcal{L'}_{s_{1,2}}^{(1)-} + \mathcal{L'}_{s_{1,2}}^{(1)+} = \sum_{k=0}^{2s_1-3}\eta'_k\Big(&\Phi^{A(2s_1-k),A'(k)}C{}_{A(3)}{}^{B}\Psi_{BA(2s_1-k-3),A'(k)} \notag \\
    &+ \Phi_{A(k),A'(2s_1-k)}C{}^{A'(3)}{}_{B'}\Psi^{A(k),B'A'(2s_1-k-3)}\Big) ,
\end{align}
where the left-hand side is defined in \eqref{eq:L_GR_diff1_spin_first}, and we used \eqref{eq:result_coeff_GR_spins(1)}. The parity is then manifest, as we managed to do for all the parity-invariant cubic interactions.


\newpage
\section*{Conclusion}
\addcontentsline{toc}{section}{Conclusion}

The expressions for all amplitudes for cubic Yang-Mills and gravitational interactions for chiral massive fields with arbitrary masses and spins have been explicitly calculated in this work. Then, parity invariance has been imposed in order to select this particular subset of cubic interactions. It generalizes the results of \cite{Cangemi:2023bpe} to all non-minimal cubic interactions and to fields of different masses and spins. Using the intermediate formulations between the symmetric and chiral descriptions (on both sides), recently proposed in \cite{Delplanque:2024bmn}, we rewrote the parity-invariant interaction terms. Doing this allowed us to get an expression that is manifestly parity-invariant, almost as manifest as it could be in the symmetric approach. Besides, we can assume, at least for cubic interactions, that all parity-invariant interactions can be constructed by writing all possible cubic terms with fields in all approaches that are symmetric under the following exchange
\begin{align}
    \Phi_{A(k),A'(\ell)} \; \leftrightarrow \; \Phi^{A(\ell),A'(k)} \qquad \text{ i.e.: } \qquad \Phi_{A(k),A'(\ell)} \; \leftrightarrow \; \mathcal{P}\Phi_{A(k),A'(\ell)} \, .
\end{align}
Therefore, a parity-invariant interaction term always invokes fields by pairs $\big(\Phi_{A(k),A'(\ell)} \, , \Phi_{A(\ell),A'(k)}\big)$, at least at the cubic level. One could consider that it gives an explanation/interpretation to the subset of cubic interactions that are parity-invariant. A future direction would be to investigate if and how this result can be extended beyond the cubic level, which might lead to meaningful progress in the control of parity for interacting massive higher-spin fields. One can also point out a result about minimal interactions. For both the Yang-Mills and gravitational cases, the minimal interaction produces amplitudes that cannot be fully obtained by the non-minimal one. Nevertheless, the complete non-parity-invariant part of it can be obtained (therefore canceled) by a non-minimal interaction. This property makes it possible to control the parity of a theory. Finally, let us mention that the non-minimal interaction that is needed to cancel the non-parity-invariant part of the minimal interaction invokes fields of each intermediate formulation.



\section*{Acknowledgment}

The author is a \emph{FRIA} fellow of the \emph{Fonds de la Recherche Scientifique - FNRS}. The author thanks Evgeny Skvortsov for suggesting this problem and for his invaluable help. The author is also grateful to Felipe Figueroa Vilar Del Valle for really useful technical discussions on amplitude calculations.



\newpage
\appendix

\noindent {\LARGE \textbf{Appendices}}
\addcontentsline{toc}{section}{Appendices}


\section{Spinor indices and parity}
\label{app:indices}

\paragraph*{$so(1,3)$ vs. $sl(2,\mathbb{C})$ indices}
\texttt{ }

\noindent The isomorphism between the Lorentz algebra $so(1,3)$ and $sl(2,\mathbb{C})$ allows rewriting the Lorentz indices $\mu$ into a pair of self-dual/anti-self-dual $sl(2,\mathbb{C})$ indices $AA'$ thanks to the Pauli matrices $\sigma_{\mu}^{AA'}$:
\begin{align}
x^{AA'} = \tfrac{i\sqrt{2}}{2}\sigma_{\mu}^{AA'} x^{\mu} \, ,
\label{eq:mu_to_AA'}
\end{align}
where the Pauli matrices are
\begin{align}
    \sigma_{0}^{AA'} := \begin{pmatrix}
        1 & 0 \\
        0 & 1
    \end{pmatrix}
    , \quad
    \sigma_{1}^{AA'} := \begin{pmatrix}
        1 & 0 \\
        0 & -1
    \end{pmatrix}
    , \quad
    \sigma_{2}^{AA'} := \begin{pmatrix}
        0 & 1 \\
        1 & 0
    \end{pmatrix}
    , \quad 
    \sigma_{3}^{AA'} := \begin{pmatrix}
        0 & i \\
        -i & 0
    \end{pmatrix}
    \, ,
    \label{eq:def_Pauli}
\end{align}
and the coefficient $\tfrac{i\sqrt{2}}{2}$ is the convenient normalization so that the Lorentz scalar product is preserved in the mostly-plus signature convention for the Minkowski metric: $x^{\mu}y_{\mu} \equiv x^{\mu}y^{\nu}\eta_{\mu\nu} = x^{AA'}y_{AA'}$. It implies that $x^{AA'}$ is an anti-Hermitian matrix.

The (anti-)self-dual $sl(2,\mathbb{C})$ indices are respectively lowered and raised by the anti-symmetric Levi-Civita tensor ($\epsilon_{A'B'}$ and $\epsilon^{A'B'}$) $\epsilon_{AB}$ and $\epsilon^{AB}$ following the convention
\begin{align}
    v^A = \epsilon^{AB}v_B \, , \qquad v_A = v^B\epsilon_{BA} \, , \qquad v^{A'} = \epsilon^{A'B'}v_{B'} \, , \qquad v_{A'} = v^{B'}\epsilon_{B'A'} \, .
\end{align}
Then, we deduce
\begin{align}
    \epsilon {}_A{}^B = \delta_A^B \, , \qquad \epsilon {}^B{}_A = -\delta_A^B \, , \qquad \epsilon {}_{A'}{}^{B'} = \delta_{A'}^{B'}\, , \qquad \epsilon {}^{B'}{}_{A'} = -\delta_{A'}^{B'} \, .
\end{align}
Let us finish this part by presenting two important properties of $sl(2,\mathbb{C})$ tensors (also called \emph{spin-tensors}). Because indices run over two values and their contractions are made by an anti-symmetric object, the anti-symmetric part of a spin-tensor is proportional to its trace
\begin{align}
    T_{[AB]} \equiv \tfrac{1}{2}\epsilon_{AB}T{}_C{}^C \, , \qquad T_{[A'B']} \equiv \tfrac{1}{2}\epsilon_{A'B'}T{}_{C'}{}^{C'} \, .
\end{align}
Finally, the Fierz identity is simply deduced by the fact that a rank-3 anti-symmetric spin-tensor is automatically trivial because indices run over two values: $T_{[ABC]} \equiv 0$ (idem with primed indices). Contracting this identity with a Levi-Civita tensor leads to a useful expression of the Fierz identity
\begin{align}
    T{}_{AB}{}^B + T{}^B{}_{AB} + T{}_B{}^B{}_A \equiv 0 \, .
\end{align}

\newpage
\paragraph*{Parity}
\texttt{ }

\noindent The parity transformation $\mathcal{P}$ changes the spatial axes into the opposite directions
\begin{align}
    \mathcal{P}x^{\mu} \equiv \mathcal{P}\big(x^0, x^1, x^2, x^3\big) = \big(x^0, -x^1, -x^2, -x^3\big) \, .
\end{align}
Thanks to the isomorphism \eqref{eq:mu_to_AA'} and according to the definition \eqref{eq:def_Pauli}, we can express the parity transformation in terms of $sl(2,\mathbb{C})$ indices and we find
\begin{align}
    \mathcal{P}x^{AA'} = x_{A'A} \, ,
\end{align}
where the exchange of primed and unprimed indices corresponds to the transpose of Pauli matrices, and they have been lowered down by the Levi-Civita symbols. Then, we deduce the action of the parity transformation on spin-tensors as
\begin{align}
    \mathcal{P}\ T{}_{A_1A_2\cdots}{}^{B_1B_2\cdots}{}_{,C'_1C'_2\cdots}{}^{D'_1D'_2\cdots} = T{}^{C_1C_2\cdots}{}_{D_1D_2\cdots,}{}^{A'_1A'_2\cdots}{}_{B'_1B'_2\cdots} \, .
\end{align}
A parity-invariant (or \emph{parity-even}) object/theory is an object/theory that is invariant under this transformation. In bracket notation, a parity transformation on the object $\lra{AB}$ makes $\lrs{BA}$ (cf. infra).


\section{Spinor-helicity formalism}
\label{app:spinor-helicity}

The Einstein relation for a particle of mass $m$ says $p_{\mu}p^{\mu} = -m^2$. In spin-tensor language it says $p_{AA'}p^{AA'} = -m^2$. Seeing $p_{AA'}$ as a $2\times 2$ matrix, we have
\begin{align}
    \epsilon^{A'B'}\det(p) &= \epsilon_{AB}p^{AA'}p^{BB'} \, , \notag \\
    \Leftrightarrow \qquad 2\det(p) &= \epsilon_{AB}\epsilon_{A'B'}p^{AA'}p^{BB'} = -m^2 \, .
\end{align}
For the massless case, it says that $\det(p)=0$, so $p$ is a rank-one matrix, and we can write
\begin{align}
    p_{AA'} = i\ \ra{p}_{\!A}\, \rs{\bar{p}}_{A'} \, .
    \label{eq:pAA'=ipApA'_massless}
\end{align}
For massive cases, the matrix $p$ is rank-two and can be written as the sum of two rank-one matrices
\begin{align}
    p_{AA'} = i\ \ra{p_{\alpha}}_{\!A}\, \rs{\bar{p}^{\alpha}}_{A'} \, ,
\end{align}
where $\alpha\in \{1,2\}$. This additional index is a $so(3)\cong su(2)$ one, corresponding to the little group of a massive particle. The metric associated to these $su(2)$ indices is the Levi-Civita symbol $\epsilon_{\alpha\beta}$, using the same conventions as for the $sl(2,\mathbb{C})$ indices presented here above. Therefore, we can write this decomposition as
\begin{align}
    p_{AA'} = i\epsilon_{\alpha\beta}\ \ra{p^{\alpha}}_{\!A}\, \rs{\bar{p}^{\beta}}_{A'} \, .
    \label{eq:p_into_p_pbar}
\end{align}

\noindent Note that the $i$ factor is a convention that allows to have $p_{AA'}$ anti-Hermitian (such as $x^{AA'}$) and to have
\begin{align}
    \big(\ra{p^{\alpha}}_{\!A}\big)^{\dagger} = \rs{\bar{p}^{\alpha}}_{A'} \, .
    \label{eq:p_pbar_conj}
\end{align}
Note also that $\ra{p^{\alpha}}_{\!A}$ and $\rs{\bar{p}^{\alpha}}_{A'}$ but with upper $sl(2,\mathbb{C})$ indices are noted, respectively,
\begin{align}
    \la{p^{\alpha}}^{A} \qquad \text{ and } \qquad \ls{\bar{p}^{\alpha}}^{A'} \, .
\end{align}
The scalar products are therefore noted as
\besubeqs
\begin{align}
    \lra{p^{\alpha}q^{\beta}} &\equiv \la{p^{\alpha}}^{A}\ \ra{q^{\beta}}_{\!A} \, , \\
    \lrs{p^{\alpha}q^{\beta}} &\equiv \ls{\bar{p}^{\alpha}}^{A'}\rs{\bar{q}^{\beta}}_{A'} \, .
\end{align}
\esubeqs

The momentum $p_{AA'}$ allows to transform $\ra{p^{\alpha}}_{\!A}$ into $\rs{\bar{p}^{\alpha}}_{A'}$ and vice versa. Indeed, it is straightforward to check that
\begin{align}
    p_{AA'} \la{p_{\alpha}}^{A} = \tfrac{i}{2}\lra{p^{\beta}p_{\beta}}\ \rs{p_{\alpha}}_{A'} \qquad \text{ and } \qquad p_{AA'} \ls{p_{\alpha}}^{A'} = \tfrac{-i}{2}\lrs{p^{\beta}p_{\beta}}\ \ra{p_{\alpha}}_{\!A} \, .
    \label{eq:p_to_pbar_draft}
\end{align}
Moreover, we have
\begin{align}
    m^2 = -p^2 = -p_{AA'}p^{AA'} = \tfrac{1}{2}\lra{p^{\alpha}p_{\alpha}}\lrs{p^{\beta}p_{\beta}} \, .
\end{align}
By convention, we choose
\begin{align}
    \lra{p^{\alpha}p_{\alpha}} = \lrs{p^{\beta}p_{\beta}} = \sqrt{2}m \, .
    \label{eq:bracket_contracted=sqrt2_m}
\end{align}
By inserting it in \eqref{eq:p_to_pbar_draft}, we obtain
\besubeqs
\begin{align}
    p_{AA'} \la{p_{\alpha}}^{A} &= \tfrac{im}{\sqrt{2}}\rs{p_{\alpha}}_{A'} \, \\
    p_{AA'} \ls{p_{\alpha}}^{A'} &= \tfrac{-im}{\sqrt{2}}\ra{p_{\alpha}}_{\!A} \, .
\end{align}
\label{eq:p_to_pbar}
\esubeqs
We can write \eqref{eq:bracket_contracted=sqrt2_m} more generally as
\begin{align}
    \lra{p^{\alpha}p^{\beta}} = \lrs{p^{\alpha}p^{\beta}} = \tfrac{-m}{\sqrt{2}}\epsilon^{\alpha\beta} \, .
    \label{eq:bracket=m/sqrt2_epsilon}
\end{align}
Finally, as a convention, we consider that the relative position of indices of different kind (primed/ unprimed) does not matter. Therefore, for this to be consistent with \eqref{eq:p_into_p_pbar}, we must have that parity acts on the position of little group indices
\begin{align}
    \mathcal{P}T_{\alpha}{}^{\alpha} = T^{\alpha}{}_{\alpha} \, .
    \label{eq:parity_on_little_group_indices}
\end{align}


\section{Polarization tensors}
\label{app:polar}

Free massive fields satisfy the equations
\besubeqs
\begin{align}
    \big(\square-m^2\big)\Phi_{A(k),A'(\ell)} &= 0 \, , \\
    \partial^{AA'}\Phi_{A(k),A'(\ell)} &= 0 \, .
\end{align}
\esubeqs
For free massless fields, we can always choose the transverse gauge
\begin{align}
    \partial^{AA'}\Phi_{A(k),A'(\ell)} = 0 \, ,
\end{align}
with which the equations of motion become
\begin{align}
    \square\Phi_{A(k),A'(\ell)} = 0 \, .
\end{align}
In both cases we can write the following plane wave solution
\begin{align}
    \Phi_{A(k),A'(\ell)} = \int\!\! \tfrac{\mathrm{d}^3p}{2(2\pi)^3p_0}\Big(\varepsilon_{\text{i}}^{\textsf{a}}{}_{A(k),A'(\ell)}(p)a_{\textsf{a}}(p)e^{-ipx} + \varepsilon_{\text{o}}^{\textsf{a}}{}_{A(k),A'(\ell)}(p)a^{\dagger}_{\textsf{a}}(p)e^{ipx}\Big)_{\!\! p_0 = \sqrt{\vec{p}^2+m^2}} \, ,
    \label{eq:plane_wave_solution}
\end{align}
where $\varepsilon_{\text{i}}$ (resp. $\varepsilon_{\text{o}}$) is the polarization tensor of the incoming (resp. outgoing) particle, and where $\textsf{a}$ runs over all degrees of freedom of the field ($2s+1$ for a spin-$s$ massive field and $2$ for a massless one). The transversality imposes
\begin{align}
    p^{AA'}\varepsilon_{\text{i}/\text{o}}^{\textsf{a}}{}_{{A(k),A'(\ell)}}(p) = 0 \, ,
\end{align}
with $p^2 = 0$ for a massless field and $p^2 = -m^2$ for a massive one. A reality condition is imposed on the field in the symmetric approach, which is\footnote{The $(-1)^s$ factor comes from the fact that $x^{AA'}$ is anti-Hermitian and we want \begin{align}
    \Phi := \Phi_{A(s),A'(s)}\mathrm{d}x^{AA'}\otimes \cdots\otimes\mathrm{d}x^{AA'} \notag
\end{align} to be Hermitian.}
\begin{align}
\big(\Phi_{A(s),A'(s)}\big)^{\dagger} = (-1)^{s}\Phi_{A(s),A'(s)} \, ,
\end{align}
and which implies
\begin{align}
    \varepsilon_{\text{o}} = (-1)^s\big(\varepsilon_{\text{i}}\big)^{\dagger} \, .
    \label{eq:reality_cond_polar}
\end{align}
Renaming $\varepsilon_{\text{i}}$ simply as $\varepsilon$, the plane wave solution for the field can be written as
\begin{align}
    \Phi = \int\!\! \tfrac{\mathrm{d}^3p}{2(2\pi)^3p_0}\Big(\varepsilon^{\textsf{a}}(p)a_{\textsf{a}}(p)e^{-ipx} + (-1)^s\big(\varepsilon^{\textsf{a}}(p)\big)^{\dagger}a^{\dagger}_{\textsf{a}}(p)e^{ipx}\Big) \, .
    \label{eq:plane_wave_massless_symmetric_generic}
\end{align}
\subparagraph*{Massive fields}
\text{ }\\
For the massive case, indices $\textsf{a}$ become the $2s$ little group indices, and a convenient expression for the polarization tensors in a generic approach is
\besubeqs
\begin{align}
    \varepsilon_{\text{i}}{}^{\alpha(k+\ell)}_{A(k),A'(\ell)}(p) &= m^{-s}\ra{p^{\alpha_1}}_{\!A_1}\cdots\ra{p^{\alpha_k}}_{\!A_k}\rs{p^{\alpha_{k+1}}}_{A'_1}\cdots\rs{p^{\alpha_{k+\ell}}}_{A'_{\ell}} \, , \\
    \varepsilon_{\text{o}}{}^{\alpha(k+\ell)}_{A(k),A'(\ell)}(p) &= (-1)^{k}m^{-s}\ra{p^{\alpha_1}}_{\!A_1}\cdots\ra{p^{\alpha_k}}_{\!A_k}\rs{p^{\alpha_{k+1}}}_{A'_1}\cdots\rs{p^{\alpha_{k+\ell}}}_{A'_{\ell}} \, .
\end{align}
\esubeqs
One can show that this definition is compatible with the reality condition \eqref{eq:reality_cond_polar} for $k=s$ (symmetric approach) and with the following definition of the fields in the two approaches in the neighboring of $\Phi_{A(k),A'(\ell)}$
\besubeqs
\label{eq:change_approach_massive_appendix}
\begin{align}
    \Phi_{A(k+1),A'(\ell-1)} &:= \sqrt{2}\ m^{-1}\partial_A{}^{A'}\Phi_{A(k),A'(\ell)} \, , \\
    \Phi_{A(k-1),A'(\ell+1)} &:= -\sqrt{2}\ m^{-1}\partial^A{}_{A'}\Phi_{A(k),A'(\ell)} \, .
\end{align}
\esubeqs
\subparagraph*{Massless fields}
\text{ }\\
Let us now look at the massless case, where the polarization tensors will be different. Indeed, the transverse gauge choice did not completely fix the gauge, there is a residual gauge that removes unphysical polarizations. Therefore, the $\textsf{a}$ index runs over only two values; let us name them $+$ and $-$. The residual gauge choice allows one to impose more constraints on polarization tensors
\begin{align}
    \varepsilon^{\pm}\cdot\varepsilon^{\pm} = 0 \qquad \text{ and } \qquad \varepsilon^{+}\cdot\varepsilon^{-} = 1 \, ,
\end{align}
that are satisfied by
\besubeqs
\begin{align}
    \varepsilon^{+}_{A(s),A'(s)}(p) &= \frac{\ra{q}_{\! A_1}\cdots\ra{q}_{\! A_s}\rs{p}_{A'_1}\cdots\rs{p}_{A'_s}}{\lra{qp}^s} \, , \\
    \varepsilon^{-}_{A(s),A'(s)}(p) &= \frac{\ra{p}_{\! A_1}\cdots\ra{p}_{\! A_s}\rs{q}_{A'_1}\cdots\rs{q}_{A'_s}}{\lrs{pq}^s} \, ,
\end{align}
\esubeqs
where $q_{AA'}$ is a reference spinor holding the residual gauge freedom, only constrained by $p\cdot q \ne 0$. Note that $(\varepsilon^+)^{\dagger} = (-1)^s\varepsilon^-$. Therefore, the plane wave solution \eqref{eq:plane_wave_massless_symmetric_generic} becomes
\begin{align}
    \Phi_{A(s),A'(s)} = \int\!\!\! \tfrac{\mathrm{d}^3p}{2(2\pi)^3p_0}\!\bigg(\!\!\Big(\varepsilon^{-}_{A(s),A'(s)}a_{-}\! +\! \varepsilon^{+}_{A(s),A'(s)}a_{+}\Big)e^{-ipx}\! +\! \Big(\varepsilon^{+}_{A(s),A'(s)}a^{\dagger}_{-}\! +\! \varepsilon^{-}_{A(s),A'(s)}a^{\dagger}_{+}\Big)e^{ipx}\bigg) .
    \label{eq:plane_wave_massless_symmetric}
\end{align}
The field contains the two helicities, but with their roles reversed for incoming and outgoing particles. Expressing the free massless field in other approaches thanks to the redefinitions
\begin{align}
    \Phi_{A(k+1),A'(\ell-1)} := \partial{}_A{}^{A'}\Phi_{A(k),A'(\ell)} \qquad\quad \text{ and }\qquad\quad \Phi_{A(k-1),A'(\ell+1)} := -\partial{}^A{}_{A'}\Phi_{A(k),A'(\ell)} \, ,
    \label{eq:change_approach_massless}
\end{align}
the plane wave solution  \eqref{eq:plane_wave_massless_symmetric} becomes
\begin{align}
    \Phi_{A(k),A'(\ell)} = \int\!\! \tfrac{\mathrm{d}^3p}{2(2\pi)^3p_0}\Big(\varepsilon^{-}_{A(k),A'(\ell)}a_{-}e^{-ipx} + (-1)^{k-s}\varepsilon^{-}_{A(k),A'(\ell)}a^{\dagger}_{+}e^{ipx}\Big) \, ,
\end{align}
for $k>\ell$, and
\begin{align}
    \Phi_{A(k),A'(\ell)} = \int\!\! \tfrac{\mathrm{d}^3p}{2(2\pi)^3p_0}\Big(\varepsilon^{+}_{A(k),A'(\ell)}a_{+}e^{-ipx} + (-1)^{\ell-s}\varepsilon^{+}_{A(k),A'(\ell)}a^{\dagger}_{-}e^{ipx}\Big) \, ,
\end{align}
for $k<\ell$, where
\besubeqs
\begin{align}
    \varepsilon^{+}_{A(k),A'(\ell)}(p) &= \frac{\ra{q}_{\! A_1}\cdots\ra{q}_{\! A_k}\rs{p}_{A'_1}\cdots\rs{p}_{A'_{\ell}}}{\lra{qp}^k} \, ,
    \label{eq:polar_massless+} \\
    \varepsilon^{-}_{A(k),A'(\ell)}(p) &= \frac{\ra{p}_{\! A_1}\cdots\ra{p}_{\! A_k}\rs{q}_{A'_1}\cdots\rs{q}_{A'_{\ell}}}{\lrs{pq}^{\ell}} \, .
    \label{eq:polar_massless-}
\end{align}
\label{eq:polar_massless}
\esubeqs

\vspace{-8mm}

\noindent We see that in a non-symmetric approach, only one helicity projection remains: ``$-$" for the self-dual side and ``$+$" for the anti-self-dual side. The symmetric approach reconciles both.

\paragraph*{Feynman rules}
\texttt{ }

Let us finish this section on polarization tensors by discussing about the Feynman rules. In this paper, we focus only on three-point vertices. The Feynman rules are therefore simple. Let us consider the diagram
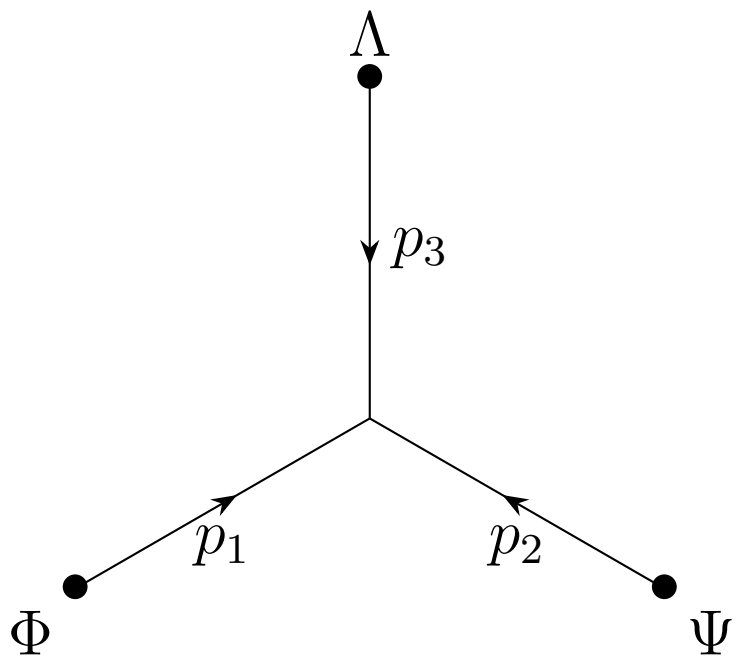
\begin{figure}[h!]
    \centering
    \begin{tikzpicture}[scale=0.75]
        \node[below right] at (3*0.866, -3*0.5) {$\Psi$} ;
        \draw[midarrow] (3*0.866, -3*0.5) - - (0,0) ;
        \node[below left] at (-3*0.866, -3*0.5) {$\Phi$} ;
        \draw[midarrow] (-3*0.866, -3*0.5) - - (0,0) ;
        \node[above] at (3*0, 3*1) {$\Lambda$} ;
        \draw[midarrow] (3*0, 3*1) - - (0,0) ;
        \node[below] at (-1.5*0.866, -1.5*0.5) {$p_1$} ;
        \node[below] at (1.5*0.866, -1.5*0.5) {$p_2$} ;
        \node[right] at (1.5*0, 1.5*1) {$p_3$} ;
        \node at (3*0.866, -3*0.5) {$\bullet$} ;
        \node at (-3*0.866, -3*0.5) {$\bullet$} ;
        \node at (3*0, 3*1) {$\bullet$} ;
    \end{tikzpicture}
\end{figure}\\
associated with the interaction $\mathcal{L}_{\text{int}}$. The corresponding amplitude is obtained by replacing the fields in $\mathcal{L}_{\text{int}}$ by their plane wave solutions \eqref{eq:plane_wave_solution} (for the corresponding incoming or outgoing part), removing the operators $a$ and $a^{\dagger}$, and multiplying it by $i$ and by a symmetry factor when some fields are identical. Incoming and outgoing particles are specified on the diagram by
\begin{figure}[h!]
    \centering
    \begin{tikzpicture}
        \draw[midarrow] (2,0) - - (0,0) ;
        \draw[midarrow] (0,1) - - (2,1) ;
        \node at (0,0) {$\bullet$} ;
        \node at (0,1) {$\bullet$} ;
        \node[right] at (3,1) {: outgoing particle,} ;
        \node[right] at (3,0) {: incoming particle.} ;
    \end{tikzpicture}
\end{figure}


\newpage
\section{Proof of the property \eqref{eq:property_amplitudes}}
\label{app:proof_polar}

In this appendix, we give a proof of the property \eqref{eq:property_amplitudes} which we rewrite here
\begin{align}
    p_1\cdot\varepsilon_3^{-}\big(\lra{1_{\alpha}2^{\beta}} - \lrs{2^{\beta}1_{\alpha}}\big) = i\lra{1_{\alpha}3}\lra{2^{\beta}3} \, .
    \label{eq:property_amplitudes_app}
\end{align}
This property has been used to find results in \cite{Cangemi:2023bpe}, and the key ingredients in the proof follow \cite{Arkani-Hamed:2017jhn}. Let us begin by recalling that for two rank-one spin-tensors $u_{A}$ and $v_{A}$, if $u_{A}v^{A} = 0$, then $u_{A} = xv_{A}$ where $x$ is a complex number. Now, let us consider a three-point scattering with two massive particles of the same mass $m$, having momentum $p_1$ and $p_2$, and one massless particle of momentum $p_3$. The conservation of total momentum says that $p_1+p_2+p_3 = 0$, which implies
\begin{align}
    (p_1+p_3)^2=p_2^2 \quad &\Leftrightarrow \quad p_1^2 + 2p_1\cdot p_3 + p_3^2 = p_2^2 \quad \Leftrightarrow \quad -m^2 + 2p_1\cdot p_3 + 0 = -m^2 \notag \\
    &\Leftrightarrow \quad p_1\cdot p_3 = 0 \quad \Leftrightarrow \quad p_1{}_{AA'}\la{3}^{A}\ls{3}^{A'} = 0 \, .
\end{align}
Therefore, we can write
\begin{align}
    \ra{3}_{\!A} = x\ m^{-1}p_1{}_{AA'}\ls{3}^{A'} \quad |\; x\in\mathbb{C} \, .
    \label{eq:3_A_propor_3^A'}
\end{align}
Multiplying the left- and right-hand sides by $p_1^{AA'}$, we get
\begin{align}
    \rs{3}_{A'} = 2(xm)^{-1}p_1{}_{AA'}\la{3}^{A} \quad |\; x\in\mathbb{C} \, .
\end{align}
Now, by using the momentum conservation, \eqref{eq:3_A_propor_3^A'} and \eqref{eq:pAA'=ipApA'_massless}, let us develop the following expression
\begin{align}
    p_1{}_{AA'}p_2{}_B{}^{A'} = -p_1{}_{AA'}\big(p_1{}_B{}^{A'} + p_3{}_B{}^{A'}\big) = \tfrac{m^2}{2}\epsilon_{AB} - ip_1{}_{AA'}\ra{3}_{\!B}\ls{3}^{A'} = \tfrac{m^2}{2}\epsilon_{AB} - i\tfrac{m}{x}\ra{3}_{\!A}\ra{3}_{\!B} \, .
\end{align}
By multiplying the left- and right-hand sides by $\la{1^{\alpha}}^{A}\la{2^{\beta}}^B$ and using \eqref{eq:p_to_pbar} we obtain
\begin{align}
    \big(\tfrac{im}{\sqrt{2}}\big)^2\lrs{2^{\beta}1^{\alpha}} &= \tfrac{m^2}{2}\lra{2^{\beta}1^{\alpha}} - i\tfrac{m}{x}\lra{1^{\alpha}3}\lra{2^{\beta}3} \notag \\
    \Leftrightarrow \quad \lra{1^{\alpha}2^{\beta}} + \lrs{1^{\alpha}2^{\beta}} &= \tfrac{-2i}{xm}\lra{1^{\alpha}3}\lra{2^{\beta}3} \, .
    \label{eq:property_amplitudes_x}
\end{align}
Finally, let us calculate the value of $x$. For this, by using \eqref{eq:polar_massless-}, let us calculate
\begin{align}
    p_1{}_{AA'}\varepsilon_{-}^{AA'} = p_1{}_{AA'}\frac{\la{3}^{A}\ls{q}^{A'}}{\lrs{3q}} = \frac{xm}{2}\frac{\rs{3}_{A'}\ls{q}^{A'}}{\lrs{3q}} \quad \Leftrightarrow \quad \frac{-2}{xm} = \frac{1}{p_1\cdot\varepsilon^-} \, .
\end{align}
Using this in \eqref{eq:property_amplitudes_x} allows us to recover \eqref{eq:property_amplitudes_app}/\eqref{eq:property_amplitudes}. \hfill $\square$

\noindent N.B.: Equivalently, we show that
\begin{align}
    p_1\cdot\varepsilon_3^{+}\big(\lra{1_{\alpha}2^{\beta}} - \lrs{2^{\beta}1_{\alpha}}\big) = -i\lrs{1_{\alpha}3}\lrs{2^{\beta}3} \, .
    \label{eq:property_amplitudes+_app}
\end{align}


\newpage
\footnotesize
\bibliographystyle{utphys}

\begin{thebibliography}{1000}

\bibitem{LIGOScientific:2016aoc}
{\bfseries LIGO Scientific, Virgo} Collaboration, B.~P. Abbott {\em et~al.},
  ``{Observation of Gravitational Waves from a Binary Black Hole Merger},''
  \href{http://dx.doi.org/10.1103/PhysRevLett.116.061102}{{\em Phys. Rev.
  Lett.} {\bfseries 116} no.~6, (2016) 061102},
  \href{http://arxiv.org/abs/1602.03837}{{\ttfamily arXiv:1602.03837 [gr-qc]}}.

\bibitem{Goldberger:2004jt}
W.~D. Goldberger and I.~Z. Rothstein, ``{An Effective field theory of gravity
  for extended objects},''
  \href{http://dx.doi.org/10.1103/PhysRevD.73.104029}{{\em Phys. Rev.}
  {\bfseries D73} (2006) 104029},
\href{http://arxiv.org/abs/hep-th/0409156}{{\ttfamily arXiv:hep-th/0409156
  [hep-th]}}.

\bibitem{Bern:2019nnu}
Z.~Bern, C.~Cheung, R.~Roiban, C.-H. Shen, M.~P. Solon, and M.~Zeng,
  ``{Scattering Amplitudes and the Conservative Hamiltonian for Binary Systems
  at Third Post-Minkowskian Order},''
  \href{http://dx.doi.org/10.1103/PhysRevLett.122.201603}{{\em Phys. Rev.
  Lett.} {\bfseries 122} no.~20, (2019) 201603},
\href{http://arxiv.org/abs/1901.04424}{{\ttfamily arXiv:1901.04424 [hep-th]}}.

\bibitem{Bern:2021dqo}
Z.~Bern, J.~Parra-Martinez, R.~Roiban, M.~S. Ruf, C.-H. Shen, M.~P. Solon, and
  M.~Zeng, ``{Scattering Amplitudes and Conservative Binary Dynamics at ${\cal
  O}(G^4)$},'' \href{http://dx.doi.org/10.1103/PhysRevLett.126.171601}{{\em
  Phys. Rev. Lett.} {\bfseries 126} no.~17, (2021) 171601},
  \href{http://arxiv.org/abs/2101.07254}{{\ttfamily arXiv:2101.07254
  [hep-th]}}.

\bibitem{Buonanno:2022pgc}
A.~Buonanno, M.~Khalil, D.~O'Connell, R.~Roiban, M.~P. Solon, and M.~Zeng,
  ``{Snowmass White Paper: Gravitational Waves and Scattering Amplitudes},'' in
  {\em {Snowmass 2021}}.
\newblock 4, 2022.
\newblock \href{http://arxiv.org/abs/2204.05194}{{\ttfamily arXiv:2204.05194
  [hep-th]}}.

\bibitem{Vaidya:2014kza}
V.~Vaidya, ``{Gravitational spin Hamiltonians from the S matrix},''
  \href{http://dx.doi.org/10.1103/PhysRevD.91.024017}{{\em Phys. Rev.}
  {\bfseries D91} no.~2, (2015) 024017},
\href{http://arxiv.org/abs/1410.5348}{{\ttfamily arXiv:1410.5348 [hep-th]}}.

\bibitem{Guevara:2017csg}
A.~Guevara, ``{Holomorphic Classical Limit for Spin Effects in Gravitational
  and Electromagnetic Scattering},''
  \href{http://dx.doi.org/10.1007/JHEP04(2019)033}{{\em JHEP} {\bfseries 04}
  (2019) 033},
\href{http://arxiv.org/abs/1706.02314}{{\ttfamily arXiv:1706.02314 [hep-th]}}.

\bibitem{Guevara:2018wpp}
A.~Guevara, A.~Ochirov, and J.~Vines, ``{Scattering of Spinning Black Holes
  from Exponentiated Soft Factors},''
  \href{http://dx.doi.org/10.1007/JHEP09(2019)056}{{\em JHEP} {\bfseries 09}
  (2019) 056},
\href{http://arxiv.org/abs/1812.06895}{{\ttfamily arXiv:1812.06895 [hep-th]}}.

\bibitem{Chung:2018kqs}
M.-Z. Chung, Y.-T. Huang, J.-W. Kim, and S.~Lee, ``{The simplest massive
  S-matrix: from minimal coupling to Black Holes},''
  \href{http://dx.doi.org/10.1007/JHEP04(2019)156}{{\em JHEP} {\bfseries 04}
  (2019) 156},
\href{http://arxiv.org/abs/1812.08752}{{\ttfamily arXiv:1812.08752 [hep-th]}}.

\bibitem{Bautista:2019tdr}
Y.~F. Bautista and A.~Guevara, ``{From Scattering Amplitudes to Classical
  Physics: Universality, Double Copy and Soft Theorems},''
\href{http://arxiv.org/abs/1903.12419}{{\ttfamily arXiv:1903.12419 [hep-th]}}.

\bibitem{Guevara:2019fsj}
A.~Guevara, A.~Ochirov, and J.~Vines, ``{Black-hole scattering with general
  spin directions from minimal-coupling amplitudes},''
  \href{http://dx.doi.org/10.1103/PhysRevD.100.104024}{{\em Phys. Rev.}
  {\bfseries D100} (2019) 104024},
\href{http://arxiv.org/abs/1906.10071}{{\ttfamily arXiv:1906.10071 [hep-th]}}.

\bibitem{Arkani-Hamed:2019ymq}
N.~Arkani-Hamed, Y.-t. Huang, and D.~O'Connell, ``{Kerr black holes as
  elementary particles},''
  \href{http://dx.doi.org/10.1007/JHEP01(2020)046}{{\em JHEP} {\bfseries 01}
  (2020) 046},
\href{http://arxiv.org/abs/1906.10100}{{\ttfamily arXiv:1906.10100 [hep-th]}}.

\bibitem{Bern:2020buy}
Z.~Bern, A.~Luna, R.~Roiban, C.-H. Shen, and M.~Zeng, ``{Spinning black hole
  binary dynamics, scattering amplitudes, and effective field theory},''
  \href{http://dx.doi.org/10.1103/PhysRevD.104.065014}{{\em Phys. Rev. D}
  {\bfseries 104} no.~6, (2021) 065014},
  \href{http://arxiv.org/abs/2005.03071}{{\ttfamily arXiv:2005.03071
  [hep-th]}}.

\bibitem{FebresCordero:2022jts}
F.~Febres~Cordero, M.~Kraus, G.~Lin, M.~S. Ruf, and M.~Zeng, ``{Conservative
  Binary Dynamics with a Spinning Black Hole at O(G3) from Scattering
  Amplitudes},'' \href{http://dx.doi.org/10.1103/PhysRevLett.130.021601}{{\em
  Phys. Rev. Lett.} {\bfseries 130} no.~2, (2023) 021601},
  \href{http://arxiv.org/abs/2205.07357}{{\ttfamily arXiv:2205.07357
  [hep-th]}}.

\bibitem{Cangemi:2022bew}
L.~Cangemi, M.~Chiodaroli, H.~Johansson, A.~Ochirov, P.~Pichini, and
  E.~Skvortsov, ``{Kerr Black Holes From Massive Higher-Spin Gauge Symmetry},''
  \href{http://dx.doi.org/10.1103/PhysRevLett.131.221401}{{\em Phys. Rev.
  Lett.} {\bfseries 131} no.~22, (2023) 221401},
  \href{http://arxiv.org/abs/2212.06120}{{\ttfamily arXiv:2212.06120
  [hep-th]}}.

\bibitem{PDG_2024}
{\bfseries Particle Data Group} Collaboration, S.~Navas {\em et~al.}, ``Review
  of particle physics,''
  \href{http://dx.doi.org/10.1103/PhysRevD.110.030001}{{\em Phys. Rev. D}
  {\bfseries 110} (Aug, 2024) 030001}.

\bibitem{Fierz:1939ix}
M.~Fierz and W.~Pauli, ``{On relativistic wave equations for particles of
  arbitrary spin in an electromagnetic field},''
  \href{http://dx.doi.org/10.1098/rspa.1939.0140}{{\em Proc. Roy. Soc. Lond. A}
  {\bfseries 173} (1939) 211--232}.

\bibitem{Singh:1974qz}
L.~P.~S. Singh and C.~R. Hagen, ``{Lagrangian formulation for arbitrary spin.
  1. The boson case},''
\href{http://dx.doi.org/10.1103/PhysRevD.9.898}{{\em Phys. Rev.} {\bfseries D9}
  (1974) 898--909}.

\bibitem{Singh:1974rc}
L.~P.~S. Singh and C.~R. Hagen, ``{Lagrangian formulation for arbitrary spin.
  2. The fermion case},''
\href{http://dx.doi.org/10.1103/PhysRevD.9.910}{{\em Phys. Rev.} {\bfseries D9}
  (1974) 910--920}.

\bibitem{deRham:2010kj}
C.~de~Rham, G.~Gabadadze, and A.~J. Tolley, ``{Resummation of Massive
  Gravity},'' \href{http://dx.doi.org/10.1103/PhysRevLett.106.231101}{{\em
  Phys. Rev. Lett.} {\bfseries 106} (2011) 231101},
  \href{http://arxiv.org/abs/1011.1232}{{\ttfamily arXiv:1011.1232 [hep-th]}}.

\bibitem{Hassan:2011zd}
S.~F. Hassan and R.~A. Rosen, ``{Bimetric Gravity from Ghost-free Massive
  Gravity},'' \href{http://dx.doi.org/10.1007/JHEP02(2012)126}{{\em JHEP}
  {\bfseries 02} (2012) 126}, \href{http://arxiv.org/abs/1109.3515}{{\ttfamily
  arXiv:1109.3515 [hep-th]}}.

\bibitem{Porrati:2009bs}
M.~Porrati and R.~Rahman, ``{Causal Propagation of a Charged Spin 3/2 Field in
  an External Electromagnetic Background},''
  \href{http://dx.doi.org/10.1103/PhysRevD.80.025009}{{\em Phys. Rev.}
  {\bfseries D80} (2009) 025009},
\href{http://arxiv.org/abs/0906.1432}{{\ttfamily arXiv:0906.1432 [hep-th]}}.

\bibitem{Buchbinder:2015uea}
I.~L. Buchbinder, V.~A. Krykhtin, and M.~Tsulaia, ``{Lagrangian formulation of
  massive fermionic higher spin fields on a constant electromagnetic
  background},'' \href{http://dx.doi.org/10.1016/j.nuclphysb.2015.04.008}{{\em
  Nucl. Phys. B} {\bfseries 896} (2015) 1--18},
  \href{http://arxiv.org/abs/1501.03278}{{\ttfamily arXiv:1501.03278
  [hep-th]}}.

\bibitem{Benakli:2023aes}
K.~Benakli, C.~A. Daniel, and W.~Ke, ``{Spin-3/2 and spin-2 charged massive
  states in a constant electromagnetic background},''
  \href{http://dx.doi.org/10.1007/JHEP03(2023)212}{{\em JHEP} {\bfseries 03}
  (2023) 212}, \href{http://arxiv.org/abs/2302.06630}{{\ttfamily
  arXiv:2302.06630 [hep-th]}}.

\bibitem{Delplanque:2024xst}
W.~Delplanque and E.~Skvortsov, ``{Massive spin three-half field in a constant
  electromagnetic background},''
  \href{http://dx.doi.org/10.1007/JHEP08(2024)173}{{\em JHEP} {\bfseries 08}
  (2024) 173}, \href{http://arxiv.org/abs/2406.14148}{{\ttfamily
  arXiv:2406.14148 [hep-th]}}.

\bibitem{Zinoviev:1983kh}
Y.~M. Zinoviev, ``{Gauge invariant description of massive high spin
  particles},'' {\em preprint IFVE-83-91} (6, 1983) .
  \url{https://inis.iaea.org/records/rtaxf-84j34}.

\bibitem{Pashnev:1989gm}
A.~I. Pashnev, ``{Composite Systems and Field Theory for a Free Regge
  Trajectory},'' \href{http://dx.doi.org/10.1007/BF01017664}{{\em Theor. Math.
  Phys.} {\bfseries 78} (1989) 272--277}.

\bibitem{Zinoviev:2001dt}
Y.~M. Zinoviev, ``{On massive high spin particles in AdS},''
  \href{http://arxiv.org/abs/hep-th/0108192}{{\ttfamily arXiv:hep-th/0108192}}.

\bibitem{Fegebank:2024yft}
A.~J. Fegebank and S.~M. Kuzenko, ``{Equivalence of gauge-invariant models for
  massive integer-spin fields},''
  \href{http://dx.doi.org/10.1103/PhysRevD.110.105014}{{\em Phys. Rev. D}
  {\bfseries 110} no.~10, (2024) 105014},
  \href{http://arxiv.org/abs/2406.02573}{{\ttfamily arXiv:2406.02573
  [hep-th]}}.

\bibitem{Skvortsov:2023jbn}
E.~Skvortsov and M.~Tsulaia, ``{Cubic action for Spinning Black Holes from
  massive higher-spin gauge symmetry},''
  \href{http://arxiv.org/abs/2312.08184}{{\ttfamily arXiv:2312.08184
  [hep-th]}}.

\bibitem{Cangemi:2023ysz}
L.~Cangemi, M.~Chiodaroli, H.~Johansson, A.~Ochirov, P.~Pichini, and
  E.~Skvortsov, ``{From higher-spin gauge interactions to Compton amplitudes
  for root-Kerr},'' \href{http://dx.doi.org/10.1007/JHEP09(2024)196}{{\em JHEP}
  {\bfseries 09} (2024) 196}, \href{http://arxiv.org/abs/2311.14668}{{\ttfamily
  arXiv:2311.14668 [hep-th]}}.

\bibitem{Ochirov:2022nqz}
A.~Ochirov and E.~Skvortsov, ``{Chiral Approach to Massive Higher Spins},''
  \href{http://dx.doi.org/10.1103/PhysRevLett.129.241601}{{\em Phys. Rev.
  Lett.} {\bfseries 129} no.~24, (2022) 241601},
  \href{http://arxiv.org/abs/2207.14597}{{\ttfamily arXiv:2207.14597
  [hep-th]}}.

\bibitem{Penrose:1965am}
R.~Penrose, ``{Zero rest mass fields including gravitation: Asymptotic
  behavior},''
\href{http://dx.doi.org/10.1098/rspa.1965.0058}{{\em Proc. Roy. Soc. Lond.}
  {\bfseries A284} (1965) 159}.

\bibitem{Woodhouse:1985id}
N.~M.~J. Woodhouse, ``{Real methods in twistor theory},''
\href{http://dx.doi.org/10.1088/0264-9381/2/3/006}{{\em Class. Quant. Grav.}
  {\bfseries 2} (1985) 257--291}.

\bibitem{Krasnov:2021nsq}
K.~Krasnov, E.~Skvortsov, and T.~Tran, ``{Actions for Self-dual Higher Spin
  Gravities},''
\href{http://arxiv.org/abs/2105.12782}{{\ttfamily arXiv:2105.12782 [hep-th]}}.

\bibitem{Sharapov:2022faa}
A.~Sharapov, E.~Skvortsov, A.~Sukhanov, and R.~Van~Dongen, ``{Minimal model of
  Chiral Higher Spin Gravity},''
  \href{http://arxiv.org/abs/2205.07794}{{\ttfamily arXiv:2205.07794
  [hep-th]}}.

\bibitem{Sharapov:2022awp}
A.~Sharapov and E.~Skvortsov, ``{Chiral Higher Spin Gravity in (A)dS${}_4$ and
  secrets of Chern--Simons Matter Theories},''
  \href{http://arxiv.org/abs/2205.15293}{{\ttfamily arXiv:2205.15293
  [hep-th]}}.

\bibitem{Sharapov:2022nps}
A.~Sharapov, E.~Skvortsov, A.~Sukhanov, and R.~Van~Dongen, ``{More on Chiral
  Higher Spin Gravity and convex geometry},''
  \href{http://dx.doi.org/10.1016/j.nuclphysb.2023.116152}{{\em Nucl. Phys. B}
  {\bfseries 990} (2023) 116152},
  \href{http://arxiv.org/abs/2209.15441}{{\ttfamily arXiv:2209.15441
  [hep-th]}}.

\bibitem{Cangemi:2023bpe}
L.~Cangemi, M.~Chiodaroli, H.~Johansson, A.~Ochirov, P.~Pichini, and
  E.~Skvortsov, ``{Compton Amplitude for Rotating Black Hole from QFT},''
  \href{http://dx.doi.org/10.1103/PhysRevLett.133.071601}{{\em Phys. Rev.
  Lett.} {\bfseries 133} no.~7, (2024) 071601},
  \href{http://arxiv.org/abs/2312.14913}{{\ttfamily arXiv:2312.14913
  [hep-th]}}.

\bibitem{Delplanque:2024bmn}
W.~Delplanque, ``{All actions for free massive higher-spin fields},''
  \href{http://dx.doi.org/10.1103/PhysRevD.111.045015}{{\em Phys. Rev. D}
  {\bfseries 111} no.~4, (2025) 045015},
  \href{http://arxiv.org/abs/2411.03463}{{\ttfamily arXiv:2411.03463
  [hep-th]}}.

\bibitem{Delplanque:2024enh}
W.~Delplanque and E.~Skvortsov, ``{Symmetric vs. chiral approaches to massive
  fields with spin},'' \href{http://dx.doi.org/10.1088/1361-6382/ad8f27}{{\em
  Class. Quant. Grav.} {\bfseries 41} (2024) 245018},
  \href{http://arxiv.org/abs/2405.13706v2}{{\ttfamily arXiv:2405.13706v2
  [hep-th]}}.

\bibitem{Chalmers:1996rq}
G.~Chalmers and W.~Siegel, ``{The Selfdual sector of QCD amplitudes},''
  \href{http://dx.doi.org/10.1103/PhysRevD.54.7628}{{\em Phys. Rev.} {\bfseries
  D54} (1996) 7628--7633},
\href{http://arxiv.org/abs/hep-th/9606061}{{\ttfamily arXiv:hep-th/9606061
  [hep-th]}}.

\bibitem{Arkani-Hamed:2017jhn}
N.~Arkani-Hamed, T.-C. Huang, and Y.-t. Huang, ``{Scattering amplitudes for all
  masses and spins},'' \href{http://dx.doi.org/10.1007/JHEP11(2021)070}{{\em
  JHEP} {\bfseries 11} (2021) 070},
  \href{http://arxiv.org/abs/1709.04891}{{\ttfamily arXiv:1709.04891
  [hep-th]}}.

\end{thebibliography}


\end{document}